\documentclass[twocolumn,aps,prd,nofootinbib,superscriptaddress,floatfix]{revtex4-2}

\usepackage[utf8]{inputenc}
\usepackage[T1]{fontenc}
\usepackage{amsmath,amssymb,amsfonts,bm}
\usepackage{graphicx}
\usepackage{hyperref}
\usepackage{xcolor}
\usepackage{booktabs}
\usepackage{array}
\usepackage{orcidlink}

\hypersetup{
    colorlinks=true,
    linkcolor=blue,
    citecolor=blue,
    urlcolor=blue
}

\newcommand{\dd}{\mathrm{d}}

\begin{document}

\title{A Macroscopic Thermodynamic Representation of Dynamical Dark Energy: Bayesian Constraints from Late-Time Data and Planck Distance Priors}

\author{Lázaro L. Sales\,\orcidlink{0000-0002-5352-6642}}
 \email{lazaro0254@gmail.com}
 \affiliation{Departamento de F\'{\i}sica, Universidade Federal de Campina Grande, Caixa Postal 10071, 58429-900, Campina Grande, Para\'{\i}ba, Brazil}

 \author{Amilcar R. Queiroz\,\orcidlink{0000-0002-4785-5589}}
 \email{amilcarq@df.ufcg.edu.br}
 \affiliation{Departamento de F\'{\i}sica, Universidade Federal de Campina Grande, Caixa Postal 10071, 58429-900, Campina Grande, Para\'{\i}ba, Brazil}

 \author{K. E. L. de Farias\,\orcidlink{0000-0002-9418-9566}}
\email{klecio.lima@uaf.ufcg.edu.br}
 \affiliation{Departamento de F\'{\i}sica, Universidade Federal de Campina Grande, Caixa Postal 10071, 58429-900, Campina Grande, Para\'{\i}ba, Brazil}
\affiliation{Centre of Excellence ENSEMBLE3 Sp. z o. o., Wolczynska Str. 133, 01-919, Warsaw, Poland}

\author{Bruno W. N. Ribeiro\,\orcidlink{0000-0002-6657-263X}}
\email{bruno_wesley@uaf.ufcg.edu.br}
\affiliation{Departamento de F\'{\i}sica, Universidade Federal de Campina Grande, Caixa Postal 10071, 58429-900, Campina Grande, Para\'{\i}ba, Brazil}
\affiliation{Purple Mountain Observatory, Chinese Academy of Sciences, No. 10 Yuanhua Road, Nanjing 210023, China}

\date{\today}

\begin{abstract}
We investigate a macroscopic thermodynamic representation of dark energy motivated by the effective chemical-potential sector of nonextensive statistics.  The first law of thermodynamics in a physical FLRW volume maps the evolution of the thermodynamic variable $\xi_q$ exactly onto the continuity equation of an effective perfect fluid.  For a constant reduced effective chemical potential and a temperature scaling inversely with the scale factor, we bound the logarithmic departure from the cosmological constant trajectory.   We compare the $\Lambda$CDM model with the nested $\alpha$CDM and $\alpha\beta$CDM models.  The background includes photons and a minimal massive neutrino sector.  Bayesian constraints are obtained from cosmic chronometer measurements, supernovae from the Pantheon+ sample, and DESI DR2 BAO observables.  We call this late-time combination the Baseline and analyze it with the supernova absolute magnitude marginalized analytically and a free sound horizon, as well as after adding the correlated Planck 2018 distance priors.  For the Baseline, $\alpha$CDM gives $\alpha=-0.401^{+0.132}_{-0.128}$ and is moderately preferred, $\Delta\ln Z=1.49\pm0.31$, while the second deformation is not required.  With Planck distance priors, $\alpha\beta$CDM gives $\alpha=-0.708\pm0.221$ and $\beta=1.354^{+0.534}_{-0.524}$.  It improves the refined maximum likelihood statistic by $\Delta\chi^2_{\rm MAP}=11.32$ (nominally $2.92\sigma$) and gives $\Delta{\rm DIC}=-6.98$. The log evidence difference is $\Delta\ln Z=0.60\pm0.39$ relative to $\Lambda$CDM. Estimates under the fiducial priors range from 0.60 to 1.21 and agree within numerical uncertainties.  A CPL benchmark evaluated with the same compressed likelihood reaches a nominal $3.08\sigma$ and $\Delta{\rm DIC}=-8.77$, likewise without decisive Bayesian evidence.  Within $\alpha\beta$CDM, the posterior probability of a phantom crossing at positive redshift rises from $71.6\%$ to $99.2\%$ with Planck distance priors. Conditional on a crossing, the latter combination gives $z_{\rm cross}=0.353^{+0.127}_{-0.068}$. Parameter estimates remain stable under repeated sampling and prior widening. With Planck distance priors, freeing $\beta$ increases $\ln Z$ by 1.86 to 2.28 across the tested prior widths. The strength of the Bayesian preference depends on the prior volume, and the data do not decisively favor either thermodynamic extension over $\Lambda$CDM.
\end{abstract}

\maketitle

\section{Introduction}

The discovery of the accelerated expansion of the Universe from Type Ia
supernovae \cite{riess1998acceleration,perlmutter1999omega} established the
dark energy problem as a central question in fundamental physics.  In the
minimal spatially flat Lambda cold dark matter ($\Lambda$CDM) model,
acceleration is driven by a
cosmological constant with $p_\Lambda=-\rho_\Lambda$ and a strictly constant
energy density.  Together with cold dark matter, this economical hypothesis
provides a remarkably successful description of cosmic microwave background
(CMB) anisotropies, baryon acoustic oscillations (BAO),
large-scale structure, and the supernova Hubble diagram
\cite{planck2018params,brout2022pantheon}.  Its empirical success, however,
does not resolve the enormous disparity between the observed vacuum scale
and estimates based on quantum field theory, nor the coincidence that the
vacuum and matter densities are comparable at the present epoch
\cite{weinberg1989cosmological,carroll2001cosmological}.

These difficulties have motivated a broad range of alternatives in which
the accelerating component evolves dynamically.  Canonical scalar fields \cite{Ratra:1987rm},
noncanonical \cite{Geng:2015fla} and phantom sectors \cite{Caldwell:1999ew}, interactions within the dark sector \cite{Amendola:1999er},
modified gravity \cite{Clifton:2011jh,ribeiro2026constraints}, and holographic \cite{Li:2004rb} or running-vacuum constructions \cite{SolaPeracaula:2023swx} can all be
represented at the background level by an effective equation of state (EoS)
$w(z)$ \cite{copeland2006dynamics}.  Two-parameter descriptions such as the
Chevallier--Polarski--Linder (CPL) form are particularly useful for confronting
time dependence with data \cite{chevallier2001accelerating,
linder2003expansion}.  Such parametrizations are not microscopic theories,
but they provide controlled null tests: $w=-1$ is embedded as a special
case, and the data determine whether the additional dynamical directions
are statistically warranted.  Complementary model-independent approaches,
including recent cosmographic analyses combining late-time probes, provide
an additional test of the expansion history without committing to a
specific dark energy dynamics \cite{sales2026cosmography}. An alternative is to constrain the dark energy density directly, either by reconstructing its evolution from distances \cite{wang2004density} or by specifying the normalized density and the EoS at a pivot redshift \cite{montefalcone2026density}. These choices motivate asking which features of an inferred history persist when the variables used to describe it change.

The observational motivation for sharpening these tests has become more
compelling.  Planck CMB data remain accurately described by six-parameter
$\Lambda$CDM \cite{planck2018params}, while the locally calibrated distance
ladder selects a larger expansion rate \cite{riess2022shoes}; the
persistence and interpretation of this discrepancy continue to motivate
tests of physics beyond the standard model \cite{divalentino2021realm}.
More recently, BAO measurements from the Dark Energy Spectroscopic Instrument
(DESI), combined with CMB and Type Ia supernovae (SNe Ia), have shown a
preference for an evolving $w_0$--$w_a$ sector whose reported significance
depends appreciably on the adopted supernova sample and calibration
\cite{desi2024cosmology,desi2025dr2bao}.  DESI Data Release 2 (DR2) alone remains compatible
with flat $\Lambda$CDM, but its combination with complementary distance
information makes the absolute calibration and the treatment of early-time
geometry integral to any claim of dynamics.  This situation calls for new
effective descriptions, but equally for model comparison that separates a
better peak fit from genuine evidence for the enlarged parameter volume.

Thermodynamics offers an independent pathway to organizing the problem.
The relation between gravitational dynamics and horizon thermodynamics is
well established: the Einstein equation can be recovered as an equation of
state from the Clausius relation \cite{jacobson1995thermodynamics}, and the
Friedmann equations admit thermodynamic derivations at the apparent horizon
\cite{caikim2005firstlaw,akbarcai2007thermodynamic}.  These results do not by
themselves identify the dark energy microphysics, but they show that energy,
entropy, temperature, and cosmic expansion are not conceptually independent.
They also motivate asking whether the continuity equation of an effective
cosmological component can be represented by the evolution of a more
primitive thermodynamic quantity.

Nonextensive statistical mechanics \cite{tsallis2023introduction,tsallis1988possible} provides a natural setting for this question.  The Tsallis entropy generalizes the Boltzmann--Gibbs form \cite{sharp2015translation,gibbs2014elementary} and was introduced to describe systems for which long-range interactions, strong
correlations, or nonergodic phase-space structure invalidate ordinary
extensivity \cite{tsallis2023introduction}.  The long range of gravity provides a phenomenological motivation for exploring these generalizations. Applying an ensemble relation to a homogeneous cosmic component requires a separate macroscopic assumption.  Nonextensive entropy has consequently been explored in black-hole
and horizon thermodynamics and in Tsallis holographic dark energy models
\cite{tavayef2018tsallis,saridakis2018holographic}.  Most of these approaches
modify an entropy--area relation or a holographic energy bound.  The
chemical-potential sector of the nonextensive ensemble, by contrast, has
received much less attention as a possible macroscopic cosmological
variable.

In the present work, we pursue this complementary possibility.  An effective chemical potential derived for a nonrelativistic Tsallis ensemble motivates the
dimensionless combination $\xi_q=|(1-q)\bar\mu_q|$ and the phenomenological identity $mc^2=k_BT/\xi_q$ \cite{sales2026effective}. Here, $q$ is the Tsallis nonextensivity parameter and $\bar\mu_q$ is a dimensionless reduced effective chemical potential variable.  This promotion is explicitly
phenomenological: its purpose is to determine whether the resulting macroscopic evolution supplies a useful and testable representation of the dark sector, not to claim a microscopic derivation of cosmic acceleration. In analogy with the standard thermodynamic derivation in which the energy in a physical Friedmann--Lemaître--Robertson--Walker (FLRW) volume is written as
$E=Mc^2=\rho V$ \cite{dodelson2003modern,liddle2003}, we anticipate the effective postulate developed in Sec.~\ref{sec:thermodynamics},\begin{equation}
    E_\xi=M_\xi c^2=\frac{k_B T_\xi}{\xi_q}=\rho_\xi V~,
    \label{eq:macro_energy_intro}
\end{equation}
where $M_\xi$, $T_\xi$, and $\rho_\xi$ are macroscopic effective quantities
characterizing the cosmological sector; they need not coincide with the
fixed mass and kinetic temperature of an individual microscopic species. 

The objectives of this work are threefold.  First, we derive the evolution equation obeyed by $\xi_q$ from the first law of thermodynamics in an expanding FLRW volume and establish its exact equivalence to perfect fluid conservation.  Second, under a constant-$\bar\mu_q$ closure, we introduce the bounded $\alpha$CDM and $\alpha\beta$CDM deformations of the thermodynamic $q(z)$ trajectory, both containing $\Lambda$CDM as an exact nested limit; the effective density and EoS then follow from this trajectory.  Third, we perform Bayesian parameter estimation and evidence calculation using cosmic chronometers (CC), uncalibrated Pantheon+, and DESI DR2 BAO.  The absolute supernova magnitude is integrated out analytically.  A calibration-independent analysis treats $r_d$ as free, while a second analysis adds the correlated Planck 2018 distance-prior vector and computes the early-time observables in a background containing photons and a minimal massive-neutrino sector.  This design separates late-time geometrical information from the additional recombination-scale constraint and permits a direct assessment of whether a better peak likelihood compensates for the enlarged parameter volume.

The remainder of the paper is organized as follows.  Section~\ref{sec:thermodynamics}
introduces the macroscopic thermodynamic construction and its conservation law.
Section~\ref{sec:models} introduces the bounded nested models.
Section~\ref{sec:methods} presents the datasets, likelihoods, and nested-sampling
procedure.  Section~\ref{sec:results} discusses the parameter constraints,
model-selection statistics, and reconstructed EoS.  We summarize the
implications and limitations in Section~\ref{sec:conclusions}.

\section{Thermodynamic construction of the model}
\label{sec:thermodynamics}

\subsection{Nonextensive thermodynamic variable}

The thermodynamic variable $\xi_q$ used below is motivated by the effective
chemical potential introduced in the non-relativistic sector within the Tsallis
statistics \cite{sales2026effective}. In particular, the effective chemical potential is defined as
\begin{equation}
    \mu_q =
    \frac{\mu}{1-(1-q)\beta m c^2}~,
    \label{eq:mu_eff_prelim}
\end{equation}
where $\mu$ is the ordinary chemical potential, $\beta=(k_B T)^{-1}$,
$m$ is the species' rest-mass, and $q$ is the nonextensive parameter. From Eq. \eqref{eq:mu_eff_prelim}, we can define the reduced effective chemical potential as follows \cite{sales2026effective}:
\begin{equation}\label{ecp}
    \bar\mu_q =
    \frac{\mu_q}{\mu_q-\mu}
    =
    \frac{1}{1-q}\frac{k_B T}{m c^2}~.
\end{equation}

We take $T,m>0$, $q\ne1$, and exclude the pole of Eq.~\eqref{eq:mu_eff_prelim}. At $\mu=0$, Eq.~\eqref{ecp} denotes the continuous limit of the ratio. Here $\beta$ denotes inverse temperature only. In Sec.~\ref{sec:models} the same symbol denotes a dimensionless deformation coefficient.

Within the nonrelativistic Tsallis framework considered in Ref. \cite{sales2026effective}, the reduced effective chemical potential defined in Eq.~\eqref{ecp} motivates the definition of the following dimensionless ensemble-level combination:
\begin{equation}
    \xi_q^{\rm ens} \equiv |(1-q)\bar\mu_q|
    = \frac{k_{\rm B} T}{m c^2}~.
    \label{eq:xi_micro}
\end{equation}
This is an ensemble-level relation within the adopted statistical framework, rather than a general microscopic law. It provides the alternative representation $mc^2=k_{\rm B}T/\xi_q^{\rm ens}$ of the rest-energy scale of a nonrelativistic species. To construct a cosmological description, we follow the standard macroscopic use of $E=Mc^2=\rho V$ in the thermodynamic derivation of the fluid equation \cite{dodelson2003modern,liddle2003}. By analogy with the ensemble-level relation above, we introduce the following effective-sector postulate:
\begin{equation}
    E_\xi\equiv M_\xi c^2
    =\frac{k_{\rm B} T_\xi}{\xi_q}
    =\rho_\xi V~.
    \label{eq:Eq_def}
\end{equation}
Equation~\eqref{eq:Eq_def} is the thermodynamic starting point of our FLRW construction. The quantities $M_\xi$, $T_\xi$, and $\xi_q$ characterize a macroscopic effective sector and are generally not identified with the fixed particle mass $m$, the ensemble temperature $T$, and $\xi_q^{\rm ens}$ in Eq.~\eqref{eq:xi_micro}. The relation in Eq.~\eqref{eq:xi_micro} motivates the form of the phenomenological ansatz in Eq.~\eqref{eq:Eq_def}. This assumption will be tested through its cosmological consequences.

\subsection{FLRW background and effective energy density}

We consider a homogeneous and isotropic FLRW spacetime with line element
\begin{equation}
    \dd s^2 = -c^2\dd t^2 + a^2(t)\left[\frac{\dd r^2}{1-k r^2}+r^2\dd\Omega^2\right]~,
\end{equation}
where $a(t)$ is the scale factor, $k=0,\pm1$ is the spatial-curvature
parameter, and $\dd\Omega^2=d\theta^2+\sin^2\theta\,d\phi^2$
is the line element on the unit two-sphere.  We normalize $a_0=1$, so that
$1+z=a^{-1}$.

Let $V$ denote the physical volume of a fiducial comoving FLRW domain. Since this physical volume scales as $V\propto a^3$, we have
\begin{equation}
    \frac{\dot V}{V}=3H~,
    \label{eq:Vdot}
\end{equation}
where $H=\dot a/a$ is the Hubble parameter. We impose $T_\xi=T_{\xi0}a^{-1}$ as an independent closure assumption. Neither the first law nor the ensemble relation fixes this temperature history. This assumption preserves the radiation-like thermal scaling but does not identify $T_\xi$ with the kinetic temperature of the microscopic nonrelativistic species. Hence,
\begin{equation}
    \frac{\dot T_\xi}{T_\xi}=-H~.
    \label{eq:Tdot}
\end{equation}

The macroscopic effective energy is defined as in Eq.~\eqref{eq:Eq_def}. The corresponding energy density is
\begin{equation}
    \rho_\xi \equiv \frac{E_\xi}{V}=\frac{k_B T_\xi}{\xi_q V}.
    \label{eq:rho_xi_def}
\end{equation}
Using Eqs. \eqref{eq:Vdot} and \eqref{eq:Tdot}, one immediately obtains
\begin{equation}
    \rho_\xi(z)=\rho_{\xi0}\frac{\xi_{q0}}{\xi_q(z)}(1+z)^4~,
    \label{eq:rho_xi_general}
\end{equation}
where
\begin{equation}
    \rho_{\xi0}=\frac{k_B T_{\xi0}}{\xi_{q0}V_0}~.
\end{equation}
Equation~\eqref{eq:rho_xi_general} shows that, under the adopted macroscopic scaling, the effective dark sector density contains a
$(1+z)^4$ factor, since $T_\xi\propto a^{-1}$ and
$V\propto a^3$ imply $T_\xi/V\propto a^{-4}$. This factor is a consequence of the assumed temperature law rather than a universal prediction of nonextensive statistics.
However, the full cosmological evolution of the effective nonextensive sector is governed by the dynamics of
$\xi_q(z)$. In particular, departures from a pure
cosmological constant behavior are entirely encoded in
the scaling law of the nonextensive variable $\xi_q$.

\subsection{Continuity equation for \texorpdfstring{$\xi_q$}{xi q}}

We now derive, inspired by the standard thermodynamic derivation of the cosmological fluid equation, the evolution equation satisfied by the alternative variable $\xi_q$. Consider the first law of thermodynamics for the macroscopic effective component in an adiabatic FLRW expansion,
\begin{equation}
    \dd E_\xi + p_\xi\,\dd V=0~.
    \label{eq:first_law}
\end{equation}
We treat the effective component as a separately conserved adiabatic fluid with no independent particle number variable. The chemical potential enters through $\xi_q$, so there is no separate work term $\mu\,\dd N$. An independent particle source would require an additional evolution law. We write the EoS as
\begin{equation}
    p_\xi=w_\xi \rho_\xi~.
\end{equation}
Taking the time derivative of $E_\xi$ and using Eq.~\eqref{eq:Tdot}, we obtain
\begin{equation}
    \frac{\dot E_\xi}{E_\xi}=-H-\frac{\dot\xi_q}{\xi_q}~.
    \label{eq:Edot}
\end{equation}

On the other hand, notice that
\begin{equation}
    \frac{p_\xi \dot V}{E_\xi}
    =3Hw_\xi~.
    \label{eq:pdV}
\end{equation}
Dividing Eq.~\eqref{eq:first_law} by $E_\xi\dd t$ and replacing Eqs.~\eqref{eq:Edot} and \eqref{eq:pdV}, we find
\begin{equation}
    \frac{\dot\xi_q}{\xi_q}+H(1-3w_\xi)=0~.
    \label{eq:xi_cont_t}
\end{equation}
This is the evolution equation for the nonextensive thermodynamic representation $\xi_q$. It should not be interpreted as a conservation law independent of the usual fluid equation; their exact equivalence is shown below.

It is useful to rewrite Eq. \eqref{eq:xi_cont_t} in terms of redshift. Since $\dot z=-(1+z)H$, we have
\begin{equation}
    w_\xi(z)=\frac{1}{3}\left[1-(1+z)\frac{\dd\ln\xi_q}{\dd z}\right].
    \label{eq:w_from_xi}
\end{equation}
This equation shows that the effective EoS is determined by the logarithmic slope of $\xi_q(z)$.

\subsection{Equivalence with the usual fluid continuity equation}

The usual conservation equation for a perfect fluid in an FLRW Universe is
\begin{equation}
    \dot\rho_\xi+3H(1+w_\xi)\rho_\xi=0.
    \label{eq:rho_cont}
\end{equation}
We now show that Eq. \eqref{eq:xi_cont_t} implies Eq. \eqref{eq:rho_cont}. From Eq. \eqref{eq:rho_xi_def}, we can obtain the relative rate of change of $\rho_\xi$ as
\begin{equation}
    \frac{\dot\rho_\xi}{\rho_\xi}
    =\frac{\dot T_\xi}{T_\xi}-\frac{\dot\xi_q}{\xi_q}-\frac{\dot V}{V}.
\end{equation}
By using Eqs. \eqref{eq:Vdot} and \eqref{eq:Tdot}, we may find the following expression:
\begin{equation}
    \frac{\dot\rho_\xi}{\rho_\xi}
    =-4H-\frac{\dot\xi_q}{\xi_q}.
\end{equation}
Substituting Eq. \eqref{eq:xi_cont_t} into the above result leads to Eq. \eqref{eq:rho_cont}. Hence, the $\xi_q$ formalism is dynamically equivalent, at the homogeneous background level, to an effective perfect fluid. Its novelty lies neither in introducing an additional conservation law nor in modifying the Friedmann equations, but in providing an alternative macroscopic energy representation, motivated by the effective chemical potential sector, in which the cosmic conservation law becomes an evolution equation for $\xi_q$.

To expose the role of the nonextensivity parameter itself, consider the
minimal limit in which the reduced effective chemical potential is constant,
$\bar\mu_q(z)=\bar\mu_{q0}$.  We take $\bar\mu_{q0}\ne0$ and restrict $1-q(z)$ to a branch of fixed, nonzero sign. Then $\xi_q(z)=|(1-q(z))\bar\mu_{q0}|$ and $\dd\ln|1-q|/\dd z=-q'/(1-q)$. Eq.~\eqref{eq:w_from_xi}
becomes
\begin{equation}
    w_\xi(z)=\frac{1}{3}\left[1+(1+z)
    \frac{q'(z)}{1-q(z)}\right].
    \label{eq:w_q_only}
\end{equation}
The $\Lambda$CDM background, $w_\xi=-1$, consequently corresponds to
\begin{equation}
    1-q(z)=[1-q_0](1+z)^4.
    \label{eq:q_lcdm_condition}
\end{equation}
Thus, a constant effective dark energy density does not require a constant
nonextensivity parameter; rather, it selects a specific thermodynamic
trajectory for $q(z)$.

\subsection{Mapping dark energy parametrizations into \texorpdfstring{$q(z)$}{q(z)}}

An important feature of the present framework is that the
effective EoS parameter can be directly related
to the redshift evolution of the nonextensive parameter. Eq. \eqref{eq:w_q_only} can be inverted to obtain the evolution of
$q(z)$ corresponding to any phenomenological dark energy parametrization. Therefore, we find the following law of evolution: 
\begin{equation}
    1-q(z)
    =
    (1-q_0)
    \exp
    \left[
        \int_0^z
        \frac{1-3w_\xi(z')}{1+z'}
        \,dz'
    \right],
    \label{eq:q_master}
\end{equation}
which provides a master relation connecting the nonextensive
sector to an arbitrary dark energy EoS.

As a first example, consider the widely used
Chevallier--Polarski--Linder (CPL) parametrization
\cite{chevallier2001accelerating,linder2003expansion},
\begin{equation}
    w(z)
    =
    w_0
    +
    w_a\frac{z}{1+z}.
\end{equation}
Substituting into Eq.~\eqref{eq:q_master}, one obtains
\begin{equation}
    1-q(z)
    =
    (1-q_0)
    (1+z)^{\,1-3w_0-3w_a}
    \exp
    \left[
        \frac{3w_a z}{1+z}
    \right].
    \label{eq:q_cpl}
\end{equation}

A second possibility is the logarithmic parametrization
\cite{efstathiou1999constraining},
\begin{equation}
    w(z)
    =
    w_0
    +
    w_a\ln(1+z),
\end{equation}
for which
\begin{equation}
    1-q(z)
    =
    (1-q_0)
    (1+z)^{\,1-3w_0}
    \exp
    \left[
        -\frac{3w_a}{2}
        \ln^2(1+z)
    \right].
    \label{eq:q_log}
\end{equation}

Another frequently employed model is the
Barboza--Alcaniz parametrization \cite{barboza2008parameterization},
\begin{equation}
    w(z)
    =
    w_0
    +
    w_a
    \frac{z(1+z)}
         {1+z^2},
\end{equation}
which leads to
\begin{equation}
    1-q(z)
    =
    (1-q_0)
    (1+z)^{\,1-3w_0}
    (1+z^2)^{-3w_a/2}.
    \label{eq:q_ba}
\end{equation}

Therefore, standard phenomenological descriptions of dark
energy can be reinterpreted as particular trajectories in the
space of nonextensive parameters. In this picture, the
observational constraints usually placed on $(w_0,w_a)$ can
equivalently be translated into constraints on the redshift
evolution of $q(z)$. Finally, the $\Lambda$CDM limit corresponds to $w_0=-1$ and $w_a=0$ for which all parametrizations reduce to Eq. \eqref{eq:q_lcdm_condition} and the effective dark energy density becomes constant, recovering the standard $\Lambda$CDM background evolution.

\section{Bounded deformations of the thermodynamic \texorpdfstring{$q(z)$}{q(z)} trajectory}
\label{sec:models}

The mappings above motivate us to take the nonextensive trajectory itself as
the starting point of the phenomenological construction.  This step requires
the macroscopic closure $\bar\mu_q={\rm constant}$, under which
$\xi_q(z)/\xi_{q0}=[1-q(z)]/(1-q_0)$.  We adopt the bounded variable
\begin{equation}
 x(z)=\frac{z}{1+z}=1-a,\qquad 0\leq x<1\quad(z\geq0),
\end{equation}
with $a_0=1$. The inverse mapping admits any regular EoS and therefore does not select a trajectory. We expand the logarithm of the ratio of $1-q(z)$ to its value along Eq.~\eqref{eq:q_lcdm_condition}. Normalization fixes the constant term to zero. A linear term sets the present slope, and a quadratic term is the lowest order that allows the slope to change sign. We thus take
\begin{equation}
 \frac{1-q(z)}{1-q_0}
 =(1+z)^4\exp[g(z)],\qquad
 g(z)=\alpha x+\beta x^2 .
 \label{eq:bounded_q}
\end{equation}
Equivalently,
\begin{equation}
 \frac{\xi_q(z)}{\xi_{q0}}=(1+z)^4
 \exp[\alpha x+\beta x^2].
 \label{eq:bounded_xi}
\end{equation}
Thus, it is the logarithmic departure
$\ln\{[1-q(z)]/[(1-q_0)(1+z)^4]\}=g(z)$ that is bounded over the
past light cone; $q(z)$ itself need not be bounded.  The ansatz is normalized
at $z=0$, and its deformation approaches the finite value
$g(\infty)=\alpha+\beta$.

The effective density history is not independently postulated.  It follows
from $\rho_\xi\propto(1+z)^4/\xi_q$ as
\begin{equation}
 f_\xi(z)\equiv\frac{\rho_\xi(z)}{\rho_{\xi0}}
 =\exp[-g(z)] .
 \label{eq:bounded_density}
\end{equation}
At the density level, the same ansatz is a quadratic polynomial in $1-a$ for $-\ln f_\xi$. This connects the thermodynamic construction to density parametrizations \cite{wang2004density,montefalcone2026density}. Here the coefficients specify the slope and curvature of the logarithmic departure at $x=0$, with $g'(0)=\alpha$ and $g''(0)=2\beta$ for derivatives with respect to $x$. The density ratio is positive and approaches the
finite ratio $\exp[-(\alpha+\beta)]$ as $z\rightarrow\infty$.  The continuity
equation then gives
\begin{equation}
 w_\xi(z)=-1-\frac{1}{3(1+z)}
 \left(\alpha+2\beta\frac{z}{1+z}\right).
 \label{eq:bounded_w}
\end{equation}
In particular, $w_{\xi0}=-1-\alpha/3$, while $w_\xi\to-1$ at high redshift.  Since $w_\xi(a)+1=-a[\alpha+2\beta(1-a)]/3$, a trajectory crosses the phantom divide at a finite positive redshift if and only if $\alpha(\alpha+2\beta)<0$. In that case
\begin{equation}
 z_{\rm cross}=-\frac{\alpha}{2\beta+\alpha},
 \label{eq:zcross}
\end{equation}
where the branch $\alpha<0$ and $\beta>-\alpha/2$ gives $w_{\xi0}>-1$ and $w_\xi<-1$ above the crossing.  The logical
sequence is consequently $q(z)\rightarrow\xi_q(z)\rightarrow\rho_\xi(z)
\rightarrow w_\xi(z)\rightarrow H(z)$, rather than a direct parametrization
of the density or EoS.

The normalization parameter $q_0$ cancels from $f_\xi(z)$, $w_\xi(z)$, and hence from all background observables considered below.  The data therefore constrain the shape parameters $(\alpha,\beta)$, the deformation of the thermodynamic trajectory, but cannot determine the absolute value of $q_0$.  Moreover, without the constant-$\bar\mu_q$ closure, background observations constrain only the composite quantity $\xi_q=|(1-q)\bar\mu_q|$, and the separate evolution of $q$ and $\bar\mu_q$ remains degenerate.

We analyze three exactly nested models:
\begin{align}
 \Lambda{\rm CDM}:&\quad \alpha=\beta=0,\nonumber\\
 \alpha{\rm CDM}:&\quad \alpha\ \text{free},\quad\beta=0,\nonumber\\
 \alpha\beta{\rm CDM}:&\quad \alpha,\beta\ \text{free}.
 \label{eq:model_hierarchy}
\end{align}
The first line reproduces Eq.~\eqref{eq:q_lcdm_condition} and hence a constant
effective density.  The hierarchy makes the evidence and
information-criterion comparisons direct, while the bounded deformation
prevents the effective dark energy density from acquiring a power-law
enhancement at recombination.

\subsection{Expansion history with massive neutrinos}

Defining $E(z)\equiv H(z)/H_0$, the spatially flat expansion rate used in
both analyses is
\begin{align}
 E^2(z)={}&\Omega_{r,0}^{\rm ml}a^{-4}
 +\Omega_{cb,0}a^{-3}
 +\Omega_{\nu0}F_\nu(a)
 +\Omega_{\xi0}f_\xi(z).
 \label{eq:E_massive_nu}
\end{align}
Here every density parameter is defined at the present epoch relative to the
critical energy density $\rho_{c0}=3H_0^2c^2/(8\pi G)$.  Specifically,
$\Omega_{m0}$ is the total nonrelativistic-matter density,
$\Omega_{cb,0}=\Omega_{m0}-\Omega_{\nu0}$ is the combined density of baryons
and cold dark matter, $\Omega_{\nu0}$ is the density of the massive neutrino, and
$\Omega_{\xi0}=1-\Omega_{m0}-\Omega_{r,0}^{\rm ml}$ is the effective
dark energy density.  The symbol $\Omega_{r,0}^{\rm ml}$ denotes photons plus
the neutrino species treated as massless,
\begin{equation}
 \Omega_{r,0}^{\rm ml}=\Omega_{\gamma0}
 \left[1+\frac78\left(\frac4{11}\right)^{4/3}
 N_{\rm eff}^{\rm ml}\right],
 \label{eq:massless_radiation}
\end{equation}
where $\Omega_{\gamma0}h^2=2.469\times10^{-5}
(T_{\rm CMB}/2.7255\,{\rm K})^4$, $h=H_0/(100\,{\rm km\,s^{-1}\,Mpc^{-1}})$,
and $N_{\rm eff}^{\rm ml}=N_{\rm eff}-N_{\rm eff}/3$.  We fix
$N_{\rm eff}=3.046$, $T_{\rm CMB}=2.7255\,$K, and
$\sum m_\nu=0.06\,\mathrm{eV}$ in one massive eigenstate, with
$\Omega_{\nu0}h^2=\sum m_\nu/(93.14\,\mathrm{eV})$
\cite{lesgourguespastor2006}.  Defining
$T_{\nu0}=(4/11)^{1/3}T_{\rm CMB}$,
$y(a)=m_\nu a/(k_BT_{\nu0})$,
$A_\nu=180\zeta(3)/(7\pi^4)$, and $p_\nu=1.83$, we use the analytic
approximation to the exact Fermi--Dirac energy density integral introduced
in Ref. \cite{komatsu2011wmap7}:
\begin{equation}
 F_\nu(a)=a^{-4}\left[
 \frac{1+(A_\nu y(a))^{p_\nu}}
 {1+(A_\nu y(1))^{p_\nu}}
 \right]^{1/p_\nu}.
 \label{eq:nu_transition}
\end{equation}
Equation~\eqref{eq:nu_transition} is written as a ratio to its present value,
so that $F_\nu(1)=1$.  The underlying fit reproduces exactly the relativistic
and nonrelativistic asymptotes of the Fermi--Dirac integral and is accurate at
the subpercent level throughout the transition \cite{komatsu2011wmap7}.  It
therefore recovers the $a^{-4}$ and $a^{-3}$ density scalings in the two
limits.  Consequently, $E(0)=1$ identically and $\Omega_{m0}$ denotes total
present matter, including the massive neutrino.

\section{Data and Bayesian methodology}
\label{sec:methods}

\subsection{Data sets}

We use 35 CC measurements of $H(z)$ compiled in Ref. \cite{hu2024cc}.  Their asymmetric uncertainties are implemented point by point, without a CC covariance matrix.  The likelihood is
\begin{equation}
 \ln\mathcal L_{\rm CC}=-\frac12\sum_i
 \frac{[H(z_i)-H_i]^2}{\sigma_i^2},
\end{equation}
where we use the upper uncertainty for $H(z_i)>H_i$ and the lower uncertainty otherwise. This treatment neglects correlations and shared systematic errors among chronometers.

The supernova sample consists of 1588 Pantheon+ corrected apparent magnitudes $m_{B,{\rm corr}}$ and their full statistical-plus-systematic covariance matrix \cite{brout2022pantheon,scolnic2022pantheon}.  The prediction is
\begin{equation}
 m_{B,{\rm th}}(z)=5\log_{10}\!\left[\frac{D_L(z)}{\mathrm{Mpc}}\right]+25+M_B,
\end{equation}
with the luminosity distance being
\begin{equation}
 D_L(z)=(1+z)c\int_0^z\frac{\dd z'}{H(z')}.
\end{equation}
No absolute-distance calibration is imposed.  We define the magnitude
prediction without its additive zero point as
$\mu_{\rm th}(z)\equiv5\log_{10}[D_L(z)/{\rm Mpc}]+25$, so that
$m_{B,{\rm th}}=\mu_{\rm th}+M_B$.  Writing
$\bm d=\bm m_{B,{\rm corr}}-\bm\mu_{\rm th}$,
$A=\bm d^{\rm T}{\sf P}_{\rm SN}\bm d$,
$B=\bm d^{\rm T}{\sf P}_{\rm SN}\bm 1$, and
$C=\bm1^{\rm T}{\sf P}_{\rm SN}\bm1$, integration over a common broad,
proper-flat $M_B$ prior of width $\Delta M_B=1.5$ gives, in the
wide-prior limit used in the analysis,
\begin{equation}
 \ln\mathcal L_{\rm SN,marg}=-\frac12\left(A-\frac{B^2}{C}\right)
 +\frac12\ln\frac{2\pi}{C}-\ln\Delta M_B .
 \label{eq:SN_marg}
\end{equation}
Thus, in both analyses, the supernova absolute magnitude $M_B$ is neither
fixed nor sampled; it is marginalized analytically according to Eq. \eqref{eq:SN_marg}. ${\sf P}_{\rm SN}$ is the precision matrix or the inverse of the covariance matrix. Extending the Gaussian integral to the real line assumes that the conditional mean $B/C$ lies many conditional standard deviations $C^{-1/2}$ from either boundary. We retain the same normalization in all models, so its contribution cancels in evidence differences. Only the width enters the calculation, which does not test sensitivity to the placement of finite endpoints.

For BAO, we use the 13 DESI DR2 measurements and their complete supplied covariance matrix \cite{desi2025dr2bao}.  The anisotropic measurements constrain
the transverse observable $D_M/r_d$ and the radial observable $D_H/r_d$,
whereas the isotropic measurements constrain the volume-averaged observable
$D_V/r_d$.  In a spatially flat background, the transverse comoving distance
is
\begin{equation}
 D_M(z)=c\int_0^z\frac{\dd z'}{H(z')}.
 \label{eq:DM_bao}
\end{equation}
The Hubble distance, which characterizes the radial BAO scale, is
\begin{equation}
 D_H(z)=\frac{c}{H(z)}.
 \label{eq:DH_bao}
\end{equation}
Finally, the isotropic distance combines the transverse and radial information
as
\begin{equation}
 D_V(z)=\left[zD_M^2(z)D_H(z)\right]^{1/3}.
 \label{eq:DV_bao}
\end{equation}
The BAO likelihood is
\begin{equation}
 -2\ln\mathcal L_{\rm BAO}=\Delta\bm D^{\rm T}{\sf P}_{\rm BAO}\Delta\bm D.
 \label{eq:BAO_likelihood}
\end{equation}
The public DESI data used here were obtained from the Cobaya sampler GitHub repository.\footnote{\url{https://github.com/CobayaSampler/bao_data}}

The second analysis adds the Planck 2018 TT,TE,EE+lowE distance priors
$(R,\ell_A,\omega_b)$, where $\omega_b\equiv\Omega_{b0}h^2$ is the present
physical baryon density \cite{wangmukho2007,wang2013distance,chen2019distance,planck2018params}.
We use the mean
\begin{equation}
 \bm v_{\rm P}=(1.750235,\ 301.4707,\ 0.02235976)
\end{equation}
and the precision matrix from Ref. \cite{chen2019distance},
\begin{widetext}
\begin{equation}
 {\sf P}_{\rm P}=\begin{pmatrix}
94392.3971&-1360.4913&1664517.2916\\
-1360.4913&161.4349&3671.6180\\
1664517.2916&3671.6180&79719182.5162
\end{pmatrix}.
\end{equation}
\end{widetext}
With $\Delta\bm v=\bm v_{\rm th}-\bm v_{\rm P}$, the compressed CMB
likelihood is
\begin{equation}
 -2\ln\mathcal L_{\rm CMB}
 =\Delta\bm v^{\rm T}{\sf P}_{\rm P}\Delta\bm v,
 \label{eq:cmb_likelihood}
\end{equation}
up to a data-dependent normalization common to every model.  The ordering of
both the vector and matrix is $(R,\ell_A,\omega_b)$.
We employ the following CMB observables: 
\begin{equation}
 R=\sqrt{\Omega_{m0}}\frac{H_0D_M(z_*)}{c},\qquad
 \ell_A=\pi\frac{D_M(z_*)}{r_s(z_*)}.
\end{equation}
Here $R$ is the CMB shift parameter, which encodes the scaled comoving
distance to photon decoupling, and $\ell_A$ is the acoustic angular scale,
which relates that distance to the comoving sound horizon $r_s(z_*)$ at the
decoupling redshift $z_*$.  Both quantities are dimensionless.

The decoupling redshift is evaluated with the Hu--Sugiyama fit
\cite{husugiyama1996}, in which $\omega_m\equiv\Omega_{m0}h^2$ is the present
physical total matter density, including the massive-neutrino contribution,
\begin{align}
 z_*={}&1048[1+0.00124\omega_b^{-0.738}]
 [1+g_1\omega_m^{g_2}],\nonumber\\
 g_1={}&\frac{0.0783\omega_b^{-0.238}}{1+39.5\omega_b^{0.763}},
 \qquad g_2=\frac{0.560}{1+21.1\omega_b^{1.81}}.
 \label{eq:zstar_fit}
\end{align}
The comoving sound horizon at decoupling is
\begin{equation}
 r_s(z_*)=\int_{z_*}^{\infty}\frac{c_s(z)}{H(z)}\dd z,
 \label{eq:sound_horizon}
\end{equation}
in which $c_s$ is the sound speed of the tightly coupled photon--baryon
fluid, given by
\begin{equation}
 c_s(z)=\frac{c}{\sqrt{3[1+R_b(z)]}},
 \label{eq:photon_baryon_sound_speed}
\end{equation}
where the baryon-loading factor is
\begin{equation}
 R_b(z)\equiv\frac{3\rho_b(z)}{4\rho_\gamma(z)}
 =\frac{3\omega_b}{4\omega_\gamma(1+z)}.
 \label{eq:baryon_loading}
\end{equation}
Here $\omega_\gamma=\Omega_{\gamma0}h^2$ is the present physical photon
density.  The baryon-loading factor $R_b(z)$ is distinct from the CMB shift
parameter $R$ defined above.

The sound horizon $r_s(z_*)$ sets the acoustic angular scale at photon decoupling. Baryon drag persists slightly longer, so the BAO ruler $r_d$ is larger. For Baseline+CMB we evaluate $r_d$ using the calibrated fit of Ref. \cite{brieden2023tale}.
\begin{align}
 r_d={}&147.21
 \left(\frac{\omega_b}{0.02236}\right)^{-0.13}
 \left(\frac{\omega_m}{0.1432}\right)^{-0.23}\nonumber\\
 &\times\left(\frac{N_{\rm eff}}{3.04}\right)^{-0.10}{\rm Mpc}.
 \label{eq:rd_fit_final}
\end{align}
We also monitor the fractional effective-sector contribution at decoupling,
\begin{equation}
 \Omega_\xi(z_*)=\frac{\Omega_{\xi0}f_\xi(z_*)}{E^2(z_*)},
 \label{eq:early_fraction}
\end{equation}
and assign negligible likelihood to points with $\Omega_\xi(z_*)\geq0.01$. The evidence integral retains the full normalized uniform prior, including the rejected region. For the bounded hierarchy, even the widest test prior gives $f_\xi\leq e^{10}$. Since $z_*\geq1048$ in the adopted fit and $E^2(z_*)\geq\Omega_{m0}(1+z_*)^3$, the fraction is below $1.91\times10^{-4}$ throughout the tested support. Thus the veto is inactive for these three models. The same bound need not hold for the $w$CDM and CPL benchmarks, for which the veto enters the evidence. The distance-prior construction has been explicitly
validated against the full Planck likelihood for standard late-time
dark energy extensions, including CPL \cite{chen2019distance}.  Recent full-versus-compressed Planck comparisons show that CMB compression is
reliable for late-time dark energy extensions that preserve the standard
matter evolution and do not introduce appreciable additional perturbative
effects \cite{pedrotti2026compression}.  The present construction satisfies
the background criterion: baryons and cold dark matter retain their standard
$a^{-3}$ scaling, the neutrino sector is fixed, and the inferred effective
dark energy fraction at decoupling has posterior medians of order $10^{-9}$ in the three nested models.  The model does not yet
specify a perturbation prescription through the phantom crossing, however.
The Baseline+CMB significances in Sec.~\ref{sec:results} are conditional on this geometrical compression. A comparison with the full Planck likelihood would require a model for perturbations through the crossing.

\subsection{Parameters, priors, and sampling}

For the late-time analysis, the sampled vectors are
\begin{align}
 \bm\theta_\Lambda&=(H_0,\Omega_{m0},r_d),\\
 \bm\theta_1&=(H_0,\Omega_{m0},\alpha,r_d),\\
 \bm\theta_2&=(H_0,\Omega_{m0},\alpha,\beta,r_d).
\end{align}
For the Planck-prior analysis, $r_d$ is derived from Eq.~\eqref{eq:rd_fit_final} and $\omega_b$ is sampled instead.
Table \ref{tab:parameter_priors} lists the uniform priors used
in each analysis, including the prior width for the analytically marginalized
supernova absolute magnitude $M_B$. The $w$CDM benchmark fixes $w_a=0$.
The $M_B$ nuisance direction, although integrated analytically, is counted in the information-criterion parameter number.

We refer throughout to the late-time data combination
\begin{equation}
 \mathrm{Baseline}\equiv
 \mathrm{CC}+\mathrm{Pantheon}^{+}+\mathrm{DESI\ DR2}.
 \label{eq:baseline_definition}
\end{equation}
The second combination is Baseline+CMB, where CMB denotes the correlated
Planck 2018 distance priors described above.

\begin{table*}[t]
\caption{Uniform priors for the cosmological and supernova
parameters. For $M_B$, the wide-prior marginalization in
Eq.~\eqref{eq:SN_marg} depends only on the prior width. The interval for each shape coefficient is varied in Sec.~\ref{sec:robustness}. The restriction on Eq.~\eqref{eq:early_fraction} enters the Baseline+CMB likelihood, leaving the prior normalization unchanged.}
\label{tab:parameter_priors}
\centering
\begin{tabular*}{\textwidth}{@{\extracolsep{\fill}}lcll@{}}
\toprule
Parameter & Prior interval or width & Data combination & Models \\
\midrule
$H_0\,[\mathrm{km\,s^{-1}\,Mpc^{-1}}]$ & $(20,100)$ & Both & All \\
$\Omega_{m0}$ & $(0.1,0.99)$ & Both & All \\
$\alpha$ & $(-3,3)$ & Both & $\alpha$CDM, $\alpha\beta$CDM \\
$\beta$ & $(-3,3)$ & Both & $\alpha\beta$CDM \\
$r_d\,[\mathrm{Mpc}]$ & $(120,180)$ & Baseline & All \\
$\omega_b$ & $(0.005,0.04)$ & Baseline+CMB & All \\
$w_0$ & $(-3,1)$ & Baseline+CMB & $w$CDM, CPL \\
$w_a$ & $(-3,2)$ & Baseline+CMB & CPL \\
$M_B\,[\mathrm{mag}]$ & $\Delta M_B=1.5\,\mathrm{mag}$ & Both & All \\
\bottomrule
\end{tabular*}
\end{table*}

The joint likelihood is the product of the statistically independent data
likelihoods.  For a model $\mathcal M$ with parameter vector $\bm\theta$,
Bayes' theorem gives
\begin{equation}
 p(\bm\theta\mid\bm D,\mathcal M)
 =\frac{\mathcal L(\bm\theta)\pi(\bm\theta)}
 {Z_{\mathcal M}},
 \label{eq:bayes_posterior}
\end{equation}
and the Bayesian evidence is
\begin{equation}
 Z_{\mathcal M}=\int\mathcal L(\bm\theta)
 \pi(\bm\theta)\,\dd\bm\theta .
 \label{eq:bayes_evidence}
\end{equation}
where $\mathcal L(\bm\theta)\equiv
\mathcal L(\bm D\mid\bm\theta,\mathcal M)$ and
$\pi(\bm\theta)\equiv\pi(\bm\theta\mid\mathcal M)$.
Posterior exploration and evidence integration use \texttt{UltraNest}'s reactive
nested sampler \cite{skilling2006nested,buchner2016mlfriends,buchner2019nested,buchner2021ultranest}.\footnote{\url{https://johannesbuchner.github.io/UltraNest/}}
We use the 800-point runs as the primary analysis for all models, including $w$CDM and CPL, to keep the sampling settings uniform. We used \texttt{UltraNest} 4.4.0 with a minimum of 800 live points and a target effective sample size of 1000. We set the target uncertainty in $\ln Z$ to 0.10 and disable additional improvement loops. The achieved errors can therefore exceed the target. We report the estimated numerical integration errors and assess their reproducibility in Sec.~\ref{sec:robustness}. The main posterior plots are produced with \texttt{GetDist} \cite{lewis2025getdist}.\footnote{\url{https://getdist.readthedocs.io/}}
We report medians and central 68.27\% intervals. For each data combination, all primary evidence differences use the same $\Lambda$CDM run from the thermodynamic analysis. For independent integrations the variance of $\ln Z_i-\ln Z_\Lambda$ is the sum of the two integration variances. Differences sharing this reference are correlated. In direct comparisons between extensions the reference cancels, so we propagate only the errors of the two extensions.

For the tabulated likelihood-based comparisons we define the effective
deviance $D_{\rm eff}=-2\ln\mathcal L_{\rm marg}$ and use
$\mathrm{AIC}=D_{\rm eff,min}+2k$ and
$\mathrm{BIC}=D_{\rm eff,min}+k\ln N$
\cite{akaike1974,schwarz1978}.  Here $k$ includes the analytically
marginalized $M_B$ direction, and $N=1636$ for Baseline and $N=1639$ for
Baseline+CMB.  Negative $\Delta$AIC or $\Delta$BIC favors the extension.
For correlated supernovae and compressed CMB data, $N$ counts entries in the data vector. Its use in the BIC penalty is heuristic.
The marginalized and profile supernova log-likelihoods differ only by a
model-independent constant in the wide-prior limit; therefore the reported
differences in $D_{\rm eff,min}$, AIC, and BIC are identical to those obtained
from profiling over $M_B$.  Absolute deviance values retain the chosen common
likelihood normalization and should not be interpreted as standalone
goodness-of-fit probabilities.  Model comparison also uses
$\Delta\ln Z=\ln Z-\ln Z_\Lambda$.

To separate improvements in goodness-of-fit from prior-volume effects, we
also follow the frequentist model-comparison prescription used by DESI DR2
\cite{desi2025dr2bao}.
For an extension with $\nu$ additional parameters, we define
\begin{equation}
 \Delta\chi^2_{\rm MAP}
 =-2\ln\!\left(\frac{\mathcal L_{\Lambda,\rm MAP}}
 {\mathcal L_{{\rm ext},\rm MAP}}\right)
 =D_{\Lambda,\rm MAP}-D_{{\rm ext},\rm MAP},
 \label{eq:delta_chi2_map}
\end{equation}
Here, $\mathcal L_{\Lambda,{\rm MAP}}$ and
$\mathcal L_{{\rm ext},{\rm MAP}}$ are the joint likelihoods evaluated at the
maximum-a-posteriori (MAP) points of $\Lambda$CDM and of the extended model,
respectively.  Correspondingly, $D_{\Lambda,{\rm MAP}}$ and
$D_{{\rm ext},{\rm MAP}}$ are their effective deviances, with
$D=-2\ln\mathcal L$ up to a model-independent additive constant.  Thus a
positive $\Delta\chi^2_{\rm MAP}$ indicates that the extension attains a
better best fit than $\Lambda$CDM.  The integer $\nu$ is the number of
additional free parameters in the nested extension and sets the degrees of
freedom of the likelihood-ratio test.  Because all sampled priors are uniform
and the optima lie within their boundaries, the refined MAP and
maximum-likelihood points coincide.  Under the
regularity assumptions of Wilks' theorem \cite{wilks1938},
$p=P(\chi^2_\nu\geq\Delta\chi^2_{\rm MAP})$; we quote the nominal two-sided Gaussian significance $N_\sigma=\Phi^{-1}(1-p/2)$.  Starting from the sample with the highest likelihood, we minimize the negative log likelihood within the prior bounds using Powell's method in \texttt{SciPy}.\footnote{\url{https://docs.scipy.org/doc/scipy/reference/optimize.minimize-powell.html}} We set the parameter and objective tolerances to $10^{-5}$ and $10^{-7}$, respectively, and allow up to 300 iterations. We retain the sampled point if the optimizer does not improve its likelihood.

We additionally calculate the deviance information criterion
\cite{spiegelhalter2002dic},
\begin{align}
 p_D&=\langle D(\bm\theta)\rangle-D(\langle\bm\theta\rangle),\nonumber\\
 {\rm DIC}&=D(\langle\bm\theta\rangle)+2p_D
           =\langle D\rangle+p_D,
 \label{eq:dic}
\end{align}
and define $\Delta{\rm DIC}={\rm DIC}_{\rm ext}-{\rm DIC}_\Lambda$, so
negative values favor the extension.  We evaluate $D(\langle\bm\theta\rangle)$ at the vector of posterior means. This choice can make $p_D$ sensitive to posterior asymmetry. Unlike the Bayes factor, DIC measures
complexity through the posterior effective dimension $p_D$ rather than the
full prior volume.  Finally, we process flat $w$CDM and CPL through the same
Baseline+CMB likelihood, common-parameter priors, massive-neutrino
prescription, sampler settings, and numerical pipeline.  These standard
EoS parametrizations are used only as statistical benchmarks for the response
of the compressed likelihood to the $\alpha$CDM and $\alpha\beta$CDM
departures from $\Lambda$CDM.

\section{Results and discussion}
\label{sec:results}

\begin{figure*}[!t]
\centering
\includegraphics[width=.48\textwidth]{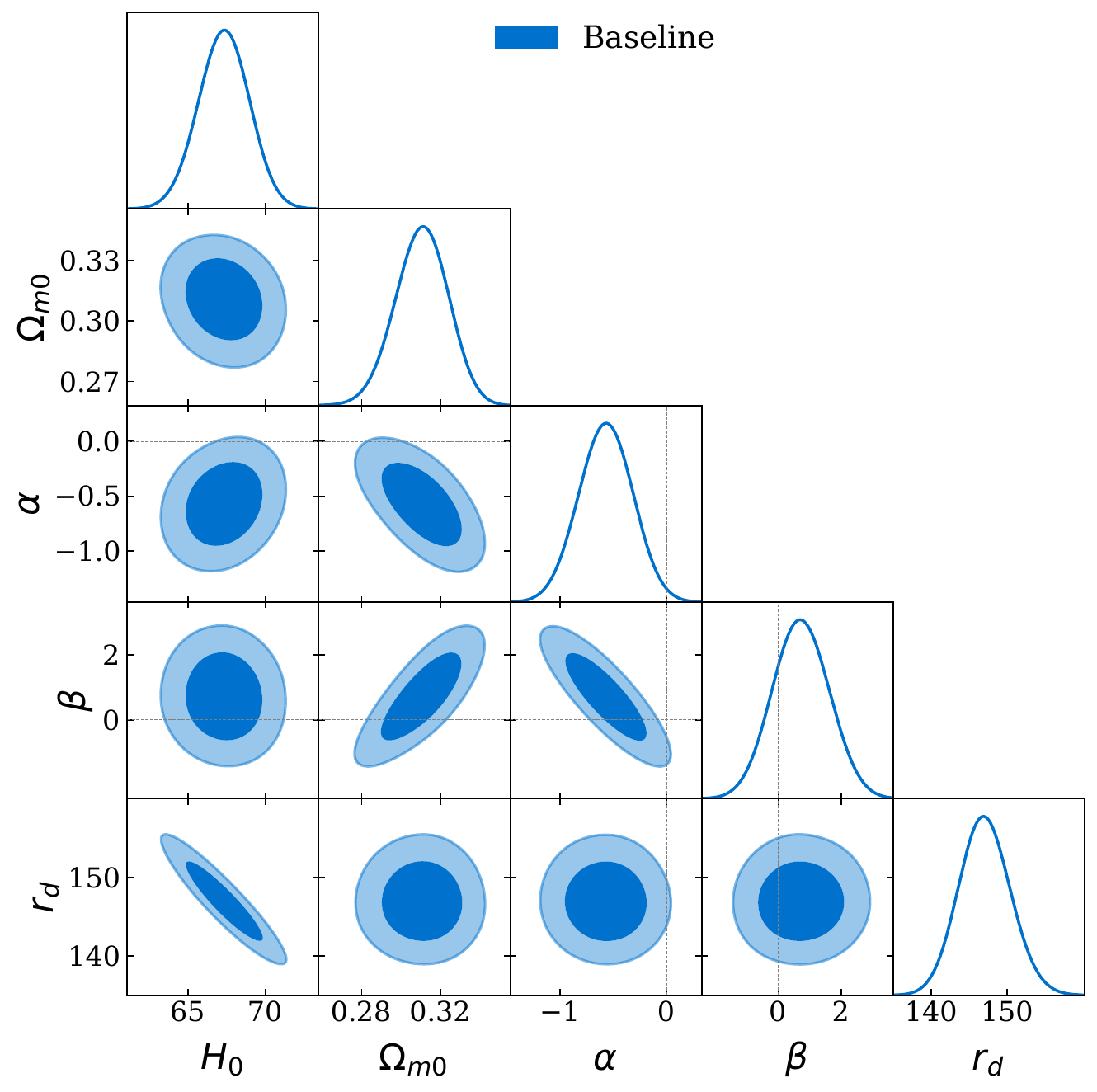}\hfill
\includegraphics[width=.48\textwidth]{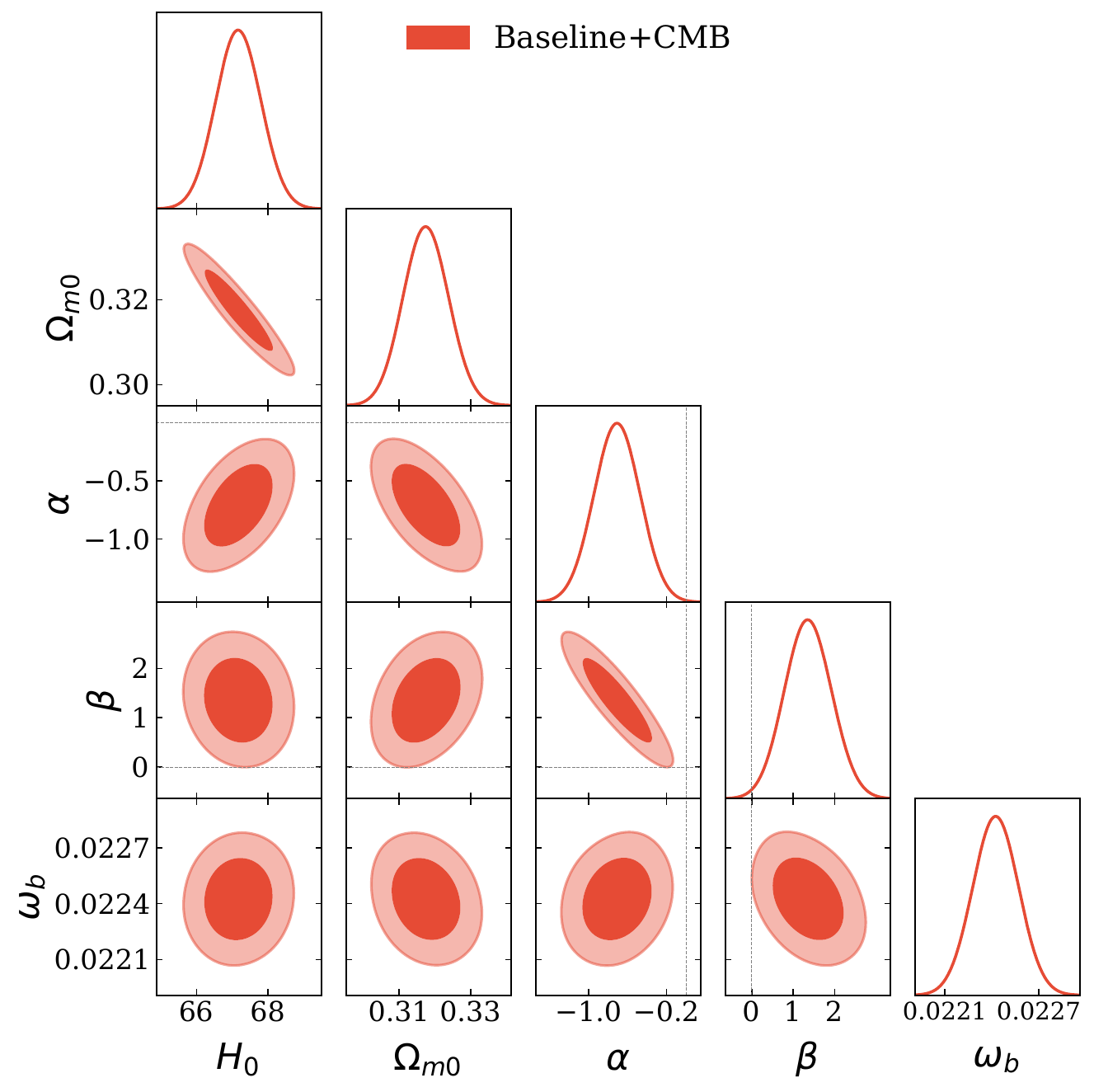}
\caption{Full marginalized posterior distributions for $\alpha\beta$CDM.
The left panel uses Baseline, with $M_B$ marginalized analytically and $r_d$
free; the right panel uses Baseline+CMB, for which $\omega_b$ is sampled and
$r_d$ is derived.  The contours enclose 68.27\% and 95.45\% posterior
probability.}
\label{fig:full_corners}
\end{figure*}

\begin{figure*}[!t]
\centering
\includegraphics[width=.48\textwidth]{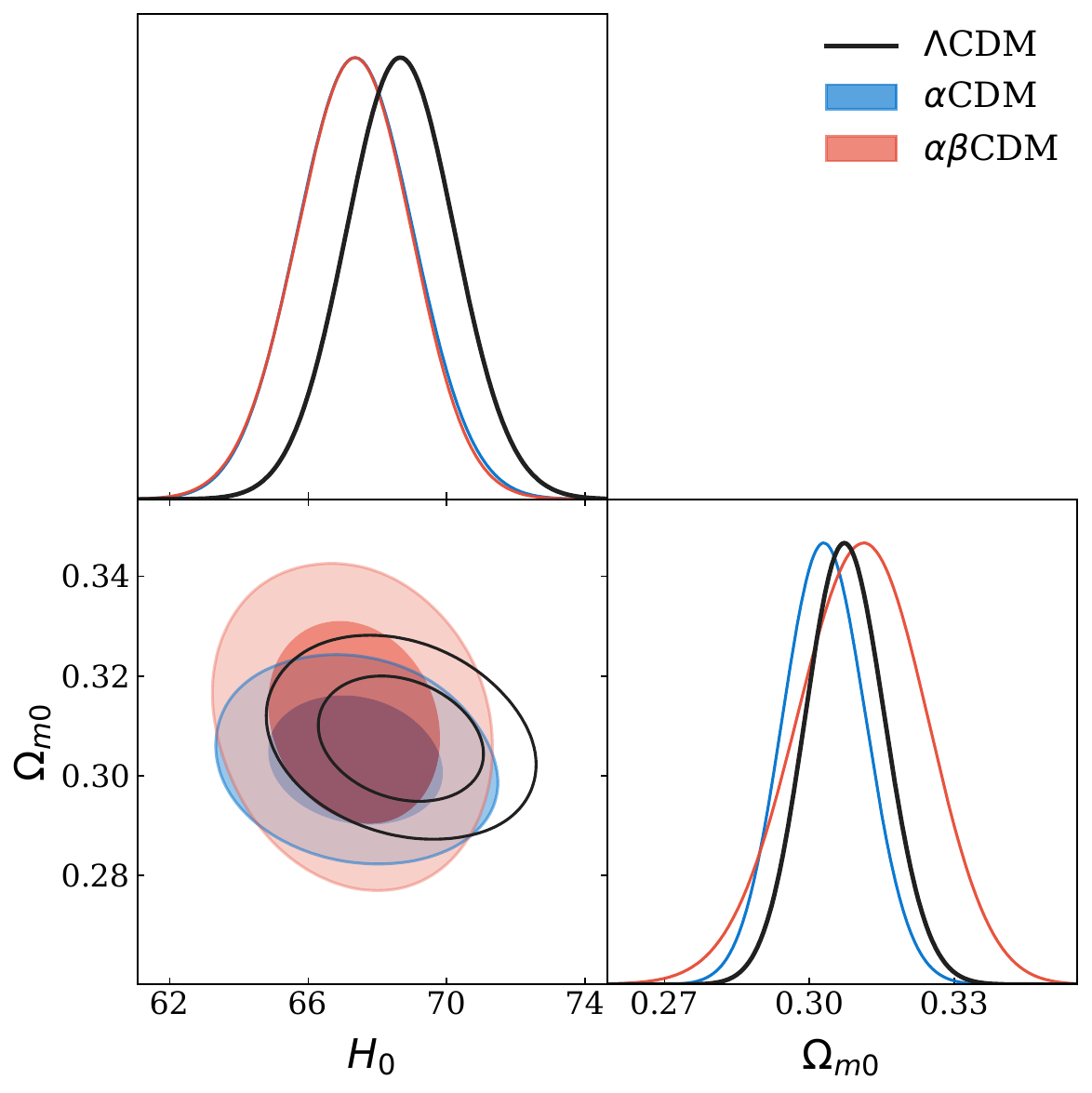}\hfill
\includegraphics[width=.48\textwidth]{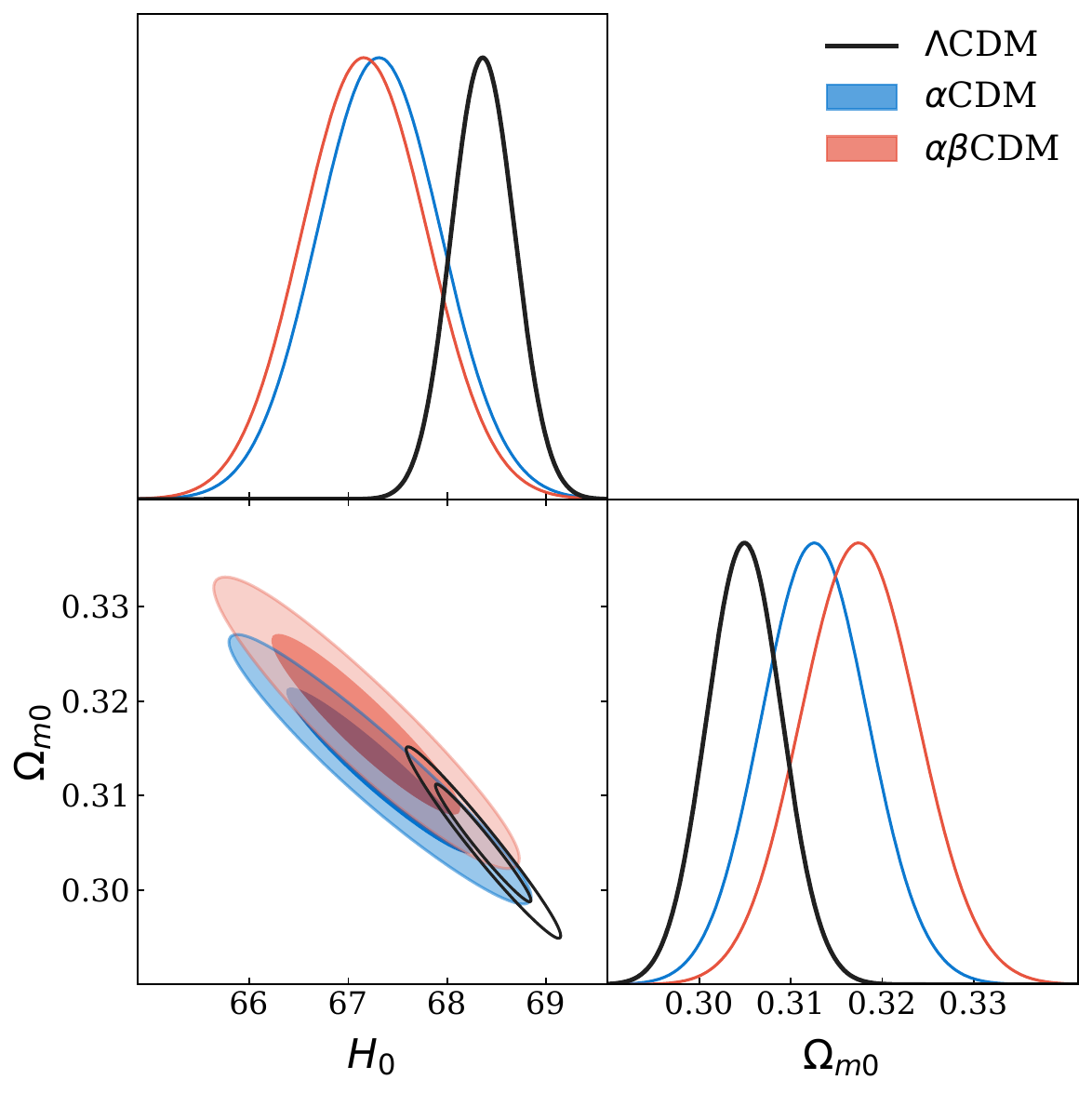}
\caption{Marginalized constraints in the common $(H_0,\Omega_{m0})$ plane for
$\Lambda$CDM, $\alpha$CDM, and $\alpha\beta$CDM.  The left panel shows
Baseline and the right panel shows Baseline+CMB.  Contours correspond to
68.27\% and 95.45\% posterior probability.}
\label{fig:common_corners}
\end{figure*}

We now present the cosmological constraints obtained with the datasets and
Bayesian methodology described in Section \ref{sec:methods} for the nested models
introduced in Section \ref{sec:models}.  We first compare the full marginalized posterior
distributions of the $\alpha\beta$CDM model obtained from Baseline and Baseline+CMB in
Fig. \ref{fig:full_corners}.  We then examine in
Fig. \ref{fig:common_corners} the two-dimensional constraints in the common
$(H_0,\Omega_{m0})$ plane for the $\Lambda$CDM, $\alpha$CDM models, and
$\alpha\beta$CDM under the same two data combinations.  We complement these
posterior comparisons with correlation diagnostics derived from the
equal-weight samples before discussing the marginalized parameter constraints
and model-selection statistics.

To quantify the degeneracies displayed in Fig. \ref{fig:full_corners}, we
calculate Pearson coefficients $r_{\rm P}$ from the equal-weight posterior
samples.  We quote coefficients only for pronounced correlations,
$|r_{\rm P}|\geq0.5$; all unquoted pairwise associations are weak or moderate.
For Baseline, the absolute-distance degeneracy is dominated by
$H_0$--$r_d$, with $r_{\rm P}=-0.953$, $-0.926$, and $-0.924$ in the
$\Lambda$CDM, $\alpha$CDM, and $\alpha\beta$CDM scenarios, respectively.  In the
two-parameter extension, the shape sector exhibits a strong
$\alpha$--$\beta$ anticorrelation ($r_{\rm P}=-0.833$); $\Omega_{m0}$ is
correlated with $\beta$ ($r_{\rm P}=0.773$) and anticorrelated with $\alpha$
($r_{\rm P}=-0.607$).  These directions explain why $\beta$ is individually
poorly determined even though a pivoted combination of $(\alpha,\beta)$ is
better localized.

Adding the Planck distance priors replaces the broad $H_0$--$r_d$ direction
by a tight geometrical $H_0$--$\Omega_{m0}$ anticorrelation.  Its correlations
are $r_{\rm P}=-0.975$, $-0.950$, and $-0.932$ for the $\Lambda$CDM, $\alpha$CDM, and
$\alpha\beta$CDM models, respectively.  In the $\Lambda$CDM picture, $H_0$ is also correlated
with $\omega_b$ ($r_{\rm P}=0.602$).  For the $\alpha$CDM model, the new parameter is
strongly correlated with $H_0$ ($r_{\rm P}=0.872$) and anticorrelated with
$\Omega_{m0}$ ($r_{\rm P}=-0.699$).  Meanwhile, in $\alpha\beta$CDM model, the dominant shape
degeneracy becomes still stronger, $r_{\rm P}(\alpha,\beta)=-0.892$, while
$r_{\rm P}(\Omega_{m0},\alpha)=-0.593$. 

The left panel of Fig. \ref{fig:common_corners} shows substantial overlap among
the three Baseline posteriors.  Relative to $\Lambda$CDM, the medians of $H_0$
shift downward by $1.30$ and $1.32\,\mathrm{km\,s^{-1}\,Mpc^{-1}}$ in
$\alpha$CDM and $\alpha\beta$CDM, corresponding to only $0.60\sigma$ and
$0.62\sigma$ when the marginal 68.27\% widths are added in quadrature.
The corresponding $\Omega_{m0}$ shifts are below $0.4\sigma$.  With CMB
compression, the same comparisons become more pronounced: $H_0$ is lower by
$1.05$ ($1.60\sigma$) in $\alpha$CDM and by $1.20\,\mathrm{km\,s^{-1}\,Mpc^{-1}}$
($1.81\sigma$) in $\alpha\beta$CDM, whereas $\Omega_{m0}$ increases by
$0.00765$ ($1.16\sigma$) and $0.01257$ ($1.77\sigma$), respectively.  These
numbers are descriptive displacement measures, not independent-data tension
statistics.  Comparing Baseline with Baseline+CMB model by model produces no
shift above $1\sigma$ because the late-time posteriors are much broader; the
largest is the $\simeq0.99\sigma$ increase in $\Omega_{m0}$ for the $\alpha$CDM model.

\subsection{Baseline constraints with a free BAO ruler}

\begin{table*}[t]
\caption{Marginal medians and central 68.27\% intervals for Baseline.}
\label{tab:late_parameters}
\centering
\normalsize
\begin{tabular*}{\textwidth}{@{\extracolsep{\fill}}lccc@{}}
\toprule
Parameter & $\Lambda$CDM & $\alpha$CDM & $\alpha\beta$CDM \\
\midrule
$H_0\,[{\rm km\,s^{-1}\,Mpc^{-1}}]$ &
$68.665^{+1.453}_{-1.465}$ &
$67.364^{+1.577}_{-1.594}$ &
$67.350^{+1.498}_{-1.552}$ \\
$\Omega_{m0}$ &
$0.3073^{+0.0081}_{-0.0074}$ &
$0.3030^{+0.0082}_{-0.0080}$ &
$0.3110^{+0.0124}_{-0.0131}$ \\
$\alpha$ & --- & $-0.401^{+0.132}_{-0.128}$ &
$-0.568^{+0.238}_{-0.244}$ \\
$\beta$ & --- & --- & $0.707^{+0.878}_{-0.838}$ \\
$r_d\,[{\rm Mpc}]$ &
$146.741^{+3.076}_{-3.001}$ &
$146.971^{+3.397}_{-3.107}$ &
$146.902^{+3.196}_{-3.030}$ \\
\bottomrule
\end{tabular*}
\end{table*}

Table \ref{tab:late_parameters} gives the fitted Baseline parameters.  In the $\Lambda$CDM model, we find
$H_0=68.665^{+1.453}_{-1.465}\,\mathrm{km\,s^{-1}\,Mpc^{-1}}$,
$\Omega_{m0}=0.3073^{+0.0081}_{-0.0074}$, and
$r_d=146.741^{+3.076}_{-3.001}\,$Mpc, with relative uncertainties of about 2.12\%,
2.52\%, and 2.07\%, respectively.  With the $\alpha$CDM model, the corresponding values are
$H_0=67.364^{+1.577}_{-1.594}\,\mathrm{km\,s^{-1}\,Mpc^{-1}}$ (2.35\%),
$\Omega_{m0}=0.3030^{+0.0082}_{-0.0080}$ (2.67\%),
$\alpha=-0.401^{+0.132}_{-0.128}$ (32.4\%), and
$r_d=146.971^{+3.397}_{-3.107}\,$Mpc (2.21\%).  Finally, the $\alpha\beta$CDM model gives
$H_0=67.350^{+1.498}_{-1.552}\,\mathrm{km\,s^{-1}\,Mpc^{-1}}$ (2.26\%),
$\Omega_{m0}=0.3110^{+0.0124}_{-0.0131}$ (4.10\%),
$\alpha=-0.568^{+0.238}_{-0.244}$ (42.4\%),
$\beta=0.707^{+0.878}_{-0.838}$, and
$r_d=146.902^{+3.196}_{-3.030}\,$Mpc (2.12\%).  The central interval for $\beta$, $[-0.131,1.585]$, includes zero. At the same time, the ruler is stable
across the hierarchy, remains far from both prior boundaries, and shows that
the preference for $\alpha<0$ is not generated by an anomalous $r_d$.

\begin{table*}[t]
\caption{Model comparison for Baseline with $M_B$ marginalized
analytically and $r_d$ free. Here $D_{\rm eff,min}$ is the minimum
effective deviance defined in Sec. \ref{sec:methods}; differences
are relative to $\Lambda$CDM.}
\label{tab:late_comparison}
\centering
\normalsize
\begin{tabular*}{\textwidth}{@{\extracolsep{\fill}}lrrrrrr@{}}
\toprule
Model & $\ln Z$ & $D_{\rm eff,min}$ & AIC & BIC &
$\Delta\ln Z$ & $(\Delta{\rm AIC},\Delta{\rm BIC})$ \\
\midrule
$\Lambda$CDM & $-748.76\pm0.17$ & 1465.80 & 1473.80 &
1495.40 & 0 & $(0,0)$ \\
$\alpha$CDM & $-747.27\pm0.26$ & 1456.59 & 1466.59 &
1493.59 & $1.49\pm0.31$ & $(-7.21,-1.81)$ \\
$\alpha\beta$CDM & $-747.91\pm0.24$ & 1455.95 & 1467.95 &
1500.35 & $0.84\pm0.29$ & $(-5.85,4.95)$ \\
\bottomrule
\end{tabular*}
\end{table*}

Table \ref{tab:late_comparison} separates fit improvement from complexity
penalties.  Relative to $\Lambda$CDM, the $\alpha$CDM model lowers
$D_{\rm eff,min}$ by 9.21.  The differences $\Delta\mathrm{AIC}=-7.21$ and $\Delta\mathrm{BIC}=-1.81$ both favor the extension, although the weaker BIC preference reflects the larger sample-size penalty.  The evidence gives
$\Delta\ln Z=1.49\pm0.31$, corresponding to a Bayes factor of about 4.4 for the fiducial prior.  Allowing $\beta$ lowers the deviance
by only another 0.64.  Consequently, the $\alpha\beta$CDM model retains a favorable
$\Delta\mathrm{AIC}=-5.85$ but has $\Delta\mathrm{BIC}=4.95$, while
$\Delta\ln Z=0.84\pm0.29$ remains weaker than for $\alpha$CDM.  With the adopted priors and complexity penalties, all three criteria rank $\alpha$CDM first. They summarize the same likelihood and are statistically dependent.

\subsection{Constraints after adding Planck distance priors}

\begin{table*}[!t]
\caption{Marginal medians and central 68.27\% intervals for Baseline+CMB.}
\label{tab:cmb_parameters}
\centering
\normalsize
\begin{tabular*}{\textwidth}{@{\extracolsep{\fill}}lccc@{}}
\toprule
Parameter & $\Lambda$CDM & $\alpha$CDM & $\alpha\beta$CDM \\
\midrule
$H_0\,[{\rm km\,s^{-1}\,Mpc^{-1}}]$ &
$68.359^{+0.307}_{-0.290}$ &
$67.310^{+0.586}_{-0.579}$ &
$67.160^{+0.598}_{-0.585}$ \\
$\Omega_{m0}$ &
$0.30494^{+0.00386}_{-0.00382}$ &
$0.31259^{+0.00544}_{-0.00535}$ &
$0.31751^{+0.00602}_{-0.00591}$ \\
$\alpha$ & --- & $-0.199^{+0.097}_{-0.091}$ & $-0.708\pm0.221$ \\
$\beta$ & --- & --- & $1.354^{+0.534}_{-0.524}$ \\
$\omega_b$ &
$0.022478^{+0.000125}_{-0.000119}$ &
$0.022550^{+0.000129}_{-0.000132}$ &
$0.022425^{+0.000135}_{-0.000139}$ \\
$r_s(z_*)\,[{\rm Mpc}]$ &
$144.385\pm0.163$ &
$144.573^{+0.191}_{-0.197}$ &
$144.236^{+0.237}_{-0.233}$ \\
$r_d\,[{\rm Mpc}]$ &
$147.241^{+0.168}_{-0.174}$ &
$147.382^{+0.194}_{-0.190}$ &
$147.125^{+0.223}_{-0.214}$ \\
$R$ &
$1.74443\pm0.00204$ &
$1.74133\pm0.00273$ &
$1.74708^{+0.00310}_{-0.00336}$ \\
$\ell_A$ &
$301.412^{+0.072}_{-0.084}$ &
$301.384\pm0.080$ &
$301.440\pm0.078$ \\
\bottomrule
\end{tabular*}
\end{table*}

Table \ref{tab:cmb_parameters} shows the much sharper geometrical calibration.
For $\Lambda$CDM, the results obtained are
$H_0=68.359^{+0.307}_{-0.290}\,\mathrm{km\,s^{-1}\,Mpc^{-1}}$ (0.44\%),
$\Omega_{m0}=0.30494^{+0.00386}_{-0.00382}$ (1.26\%), and
$\omega_b=0.022478^{+0.000125}_{-0.000119}$ (0.54\%).  The $\alpha$CDM fit
gives $H_0=67.310^{+0.586}_{-0.579}\,\mathrm{km\,s^{-1}\,Mpc^{-1}}$ (0.87\%),
$\Omega_{m0}=0.31259^{+0.00544}_{-0.00535}$ (1.73\%),
$\alpha=-0.199^{+0.097}_{-0.091}$ (47.2\%), and
$\omega_b=0.022550^{+0.000129}_{-0.000132}$ (0.58\%).  For the
$\alpha\beta$CDM model, we obtain
$H_0=67.160^{+0.598}_{-0.585}\,\mathrm{km\,s^{-1}\,Mpc^{-1}}$ (0.88\%),
$\Omega_{m0}=0.31751^{+0.00602}_{-0.00591}$ (1.88\%),
$\alpha=-0.708\pm0.221$ (31.2\%),
$\beta=1.354^{+0.534}_{-0.524}$ (39.1\%), and
$\omega_b=0.022425^{+0.000135}_{-0.000139}$ (0.61\%).  The derived quantities $r_s(z_*)$, $r_d$, $R$, and $\ell_A$ remain regular: in particular, $r_d$ changes from
$147.241^{+0.168}_{-0.174}\,$Mpc in $\Lambda$CDM to
$147.125^{+0.223}_{-0.214}\,$Mpc in $\alpha\beta$CDM, while $r_s(z_*)$
changes from $144.385\pm0.163\,$Mpc to
$144.236^{+0.237}_{-0.233}\,$Mpc.  The extension therefore shifts $H_0$
slightly downward and does not generate a high-$H_0$ solution.

\begin{table*}[!t]
\caption{Model comparison for Baseline+CMB. Here $D_{\rm eff,min}$
is the minimum effective deviance; differences are relative
to $\Lambda$CDM.}
\label{tab:cmb_comparison}
\centering
\normalsize
\begin{tabular*}{\textwidth}{@{\extracolsep{\fill}}lrrrrrr@{}}
\toprule
Model & $\ln Z$ & $D_{\rm eff,min}$ & AIC & BIC &
$\Delta\ln Z$ & $(\Delta{\rm AIC},\Delta{\rm BIC})$ \\
\midrule
$\Lambda$CDM & $-755.35\pm0.27$ & 1468.64 & 1476.64 &
1498.25 & 0 & $(0,0)$ \\
$\alpha$CDM & $-756.76\pm0.22$ & 1464.42 & 1474.42 &
1501.43 & $-1.41\pm0.35$ & $(-2.22,3.18)$ \\
$\alpha\beta$CDM & $-754.75\pm0.27$ & 1457.36 & 1469.36 &
1501.77 & $0.60\pm0.39$ & $(-7.29,3.52)$ \\
\bottomrule
\end{tabular*}
\end{table*}

Table \ref{tab:cmb_comparison} demonstrates that the added geometrical
information changes which deformation is useful.  The one-parameter model
improves $D_{\rm eff,min}$ by 4.22, enough for
$\Delta\mathrm{AIC}=-2.22$ but not for BIC
($\Delta\mathrm{BIC}=3.18$).  Its negative evidence,
$\Delta\ln Z=-1.41\pm0.35$, shows that the localized likelihood gain does not
compensate for the prior volume.  By contrast, the $\alpha\beta$CDM model improves the
minimum deviance by 11.28 and has $\Delta\mathrm{AIC}=-7.29$.  Nevertheless,
$\Delta\mathrm{BIC}=3.52$ still favors $\Lambda$CDM and
$\Delta\ln Z=0.60\pm0.39$ corresponds to a Bayes factor of about 1.8.
Within the thermodynamic hierarchy, the evidence difference
$\ln Z_{\alpha\beta}-\ln Z_\alpha=2.01\pm0.35$ moderately favors the second
deformation, but its evidence relative to $\Lambda$CDM remains inconclusive.

\subsection{Thermodynamic parameter plane}

\begin{figure*}[!t]
\centering
\includegraphics[width=.48\textwidth]{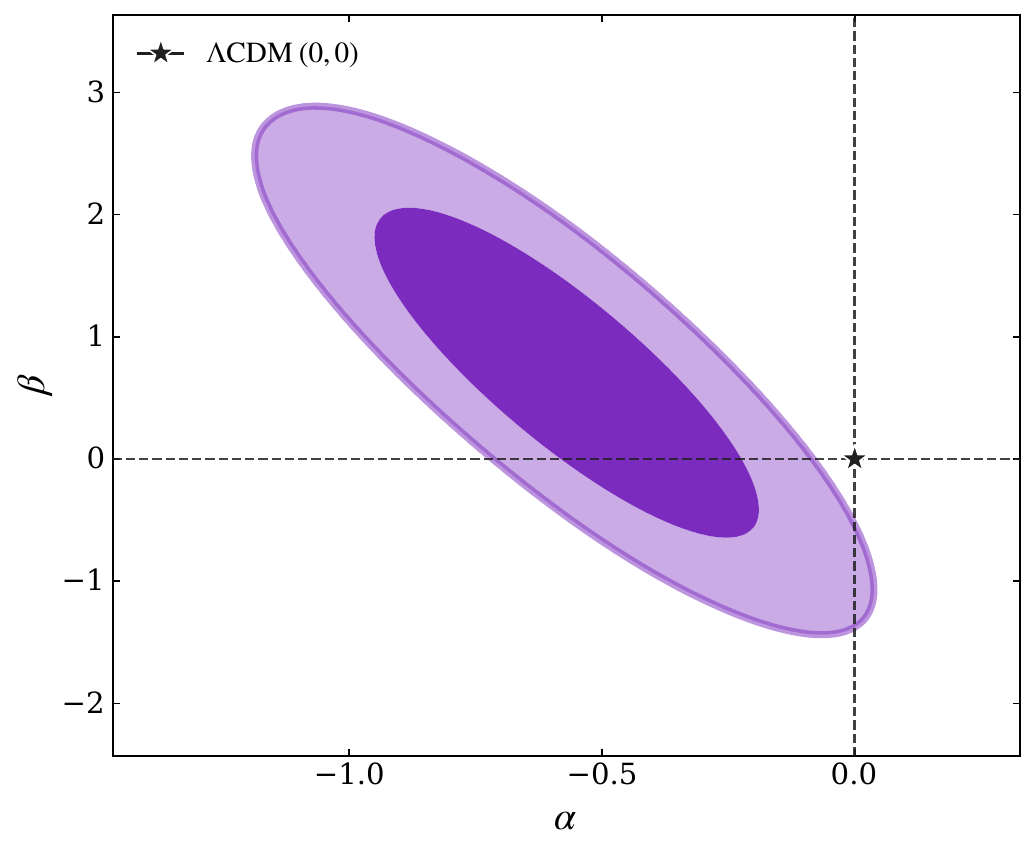}\hfill
\includegraphics[width=.48\textwidth]{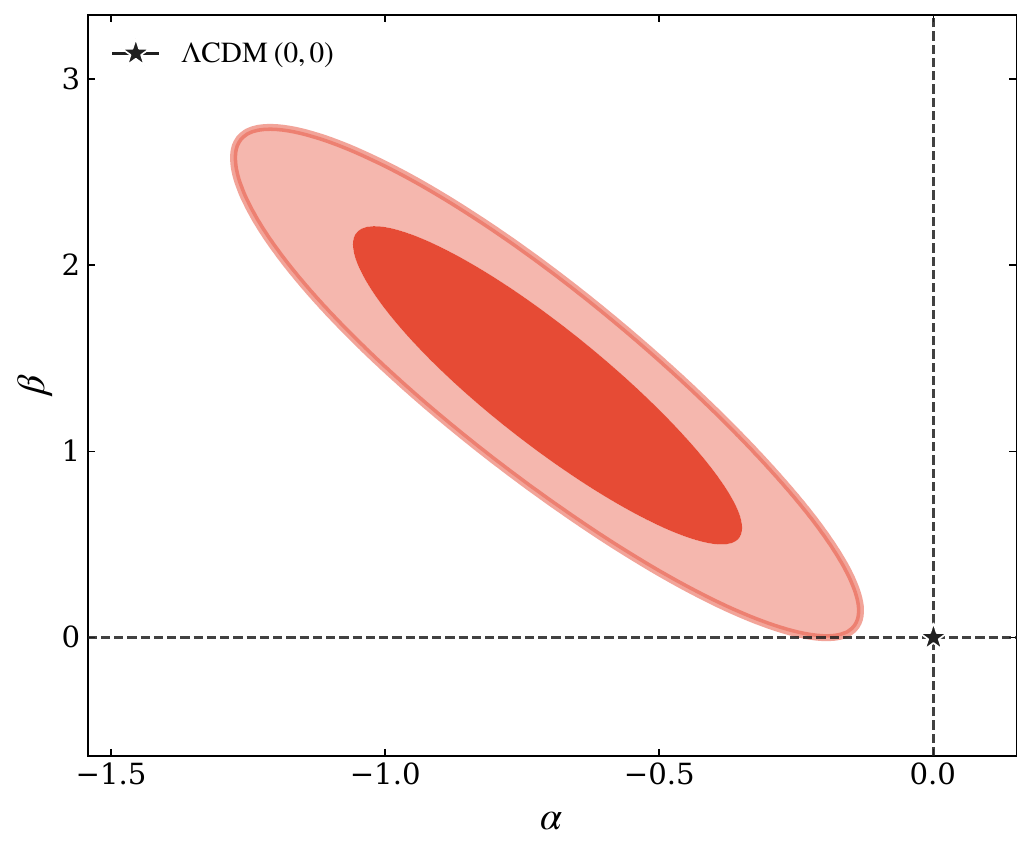}
\caption{Joint 68.27\% and 95.45\% credible regions in the $(\alpha,\beta)$
plane for $\alpha\beta$CDM.  Left: Baseline, with $M_B$ marginalized and $r_d$
free.  Right: Baseline+CMB, with $r_d$ derived from
Eq.~\eqref{eq:rd_fit_final}.  The star marks the nested $\Lambda$CDM limit
$(0,0)$.}
\label{fig:alpha_beta}
\end{figure*}

Figure \ref{fig:alpha_beta} isolates the anticorrelated shape direction already
identified in the full posterior.  Baseline gives
$\alpha=-0.568^{+0.238}_{-0.244}$ and
$\beta=0.707^{+0.878}_{-0.838}$; its elongated contour extends across a broad
range of $\beta$, consistent with the negligible gain obtained by releasing
that parameter.  The Planck distance priors rotate and contract the allowed
region toward $\alpha<0$ and $\beta>0$, yielding
$\alpha=-0.708\pm0.221$ and
$\beta=1.354^{+0.534}_{-0.524}$.  The displacement of the joint contour from
the nested point explains the improved peak likelihood, but the contour alone
does not establish model preference: its interpretation must include the
additional parameter volume quantified by AIC, BIC, DIC, and the evidence.

\subsection{Model-selection benchmark against CPL}

\begin{table}[t]
\caption{Model-selection statistics relative to $\Lambda$CDM for
Baseline+CMB. Positive $\Delta\chi^2_{\rm MAP}$ and $\Delta\ln Z$, and
negative $\Delta{\rm DIC}$, favor the extension. The nominal Wilks significance assumes the regularity conditions discussed in Sec.~\ref{sec:methods}. The effective dimension $p_D$ is 2.98 for $\Lambda$CDM and 3.88, 4.04, 4.74, and 5.14 for the four extensions in row order. The final column uses the common 800-point $\Lambda$CDM reference of Table \ref{tab:cmb_comparison}.}
\label{tab:model_selection_benchmark}
\centering
\normalsize
\setlength{\tabcolsep}{2pt}
\begin{tabular*}{\columnwidth}{@{\extracolsep{\fill}}lccccc@{}}
\toprule
Model & $n_{\rm extra}$ & $\Delta\chi^2_{\rm MAP}$ &
$N_\sigma$ & $\Delta{\rm DIC}$ & $\Delta\ln Z$ \\
\midrule
$w$CDM & 1 & 2.37 & 1.54 & $-0.55$ & $-3.40\pm0.33$ \\
$\alpha$CDM & 1 & 4.23 & 2.06 & $-2.08$ & $-1.41\pm0.35$ \\
CPL & 2 & 12.36 & 3.08 & $-8.77$ & $0.04\pm0.43$ \\
$\alpha\beta$CDM & 2 & 11.32 & 2.92 & $-6.98$ & $0.60\pm0.39$ \\
\bottomrule
\end{tabular*}
\end{table}

Table \ref{tab:model_selection_benchmark} compares the two hierarchies using the same likelihood and numerical procedure. Their uniform parameter priors induce different measures on EoS histories, so the evidence comparisons depend on the parameter ranges in Table \ref{tab:parameter_priors}. The
single-parameter extensions are not favored uniformly: $w$CDM reaches only
$1.54\sigma$, has $\Delta{\rm DIC}=-0.55$, and is strongly penalized by the
evidence, $\Delta\ln Z=-3.40\pm0.33$; $\alpha$CDM reaches $2.06\sigma$ and
$\Delta{\rm DIC}=-2.08$, but also has negative evidence,
$\Delta\ln Z=-1.41\pm0.35$.  CPL and $\alpha\beta$CDM locate a comparable
two-dimensional improvement.  CPL gives
$\Delta\chi^2_{\rm MAP}=12.36$ ($3.08\sigma$) and
$\Delta{\rm DIC}=-8.77$, compared with 11.32 ($2.92\sigma$) and $-6.98$ for
$\alpha\beta$CDM.  CPL lowers the refined MAP deviance by only 1.04 more than
$\alpha\beta$CDM, and its DIC is lower by 1.79.  Their evidence differences,
$0.04\pm0.43$ and $0.60\pm0.39$, respectively, are both inconclusive; the
direct difference $\ln Z_{\rm CPL}-\ln Z_{\alpha\beta}=-0.56\pm0.43$ does not
distinguish the two descriptions.

\begin{figure*}[!t]
\centering
\includegraphics[width=.96\textwidth]{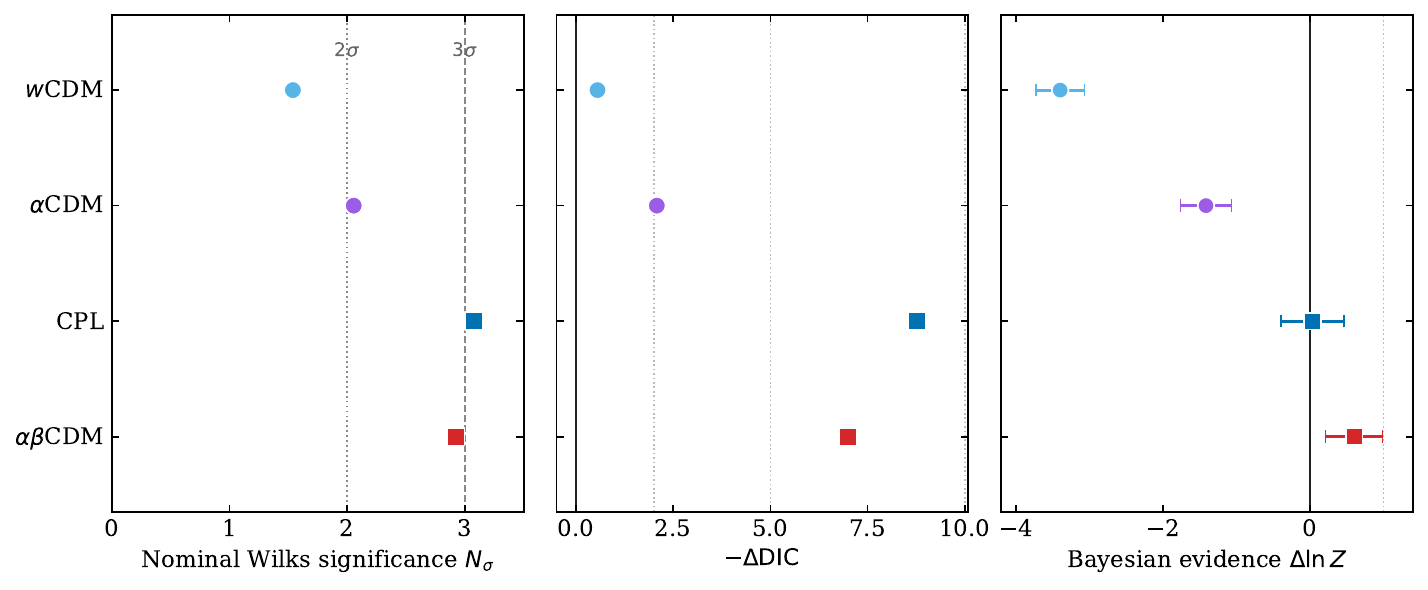}
\caption{Model-selection dashboard for $w$CDM, CPL, $\alpha$CDM, and
$\alpha\beta$CDM using Baseline+CMB.  From left to right, the panels show the
nominal Wilks significance, $-\Delta{\rm DIC}$, and the Bayesian
log-evidence difference relative to $\Lambda$CDM.  The first panel measures the size of the fit improvement. Positive values in the other panels favor the extension. Horizontal bars in the evidence panel show propagated UltraNest uncertainties. Each bar includes the same $\Lambda$CDM integration uncertainty.}
\label{fig:model_selection_dashboard}
\end{figure*}

\begin{figure*}[!t]
	\centering
	\includegraphics[width=.48\textwidth]{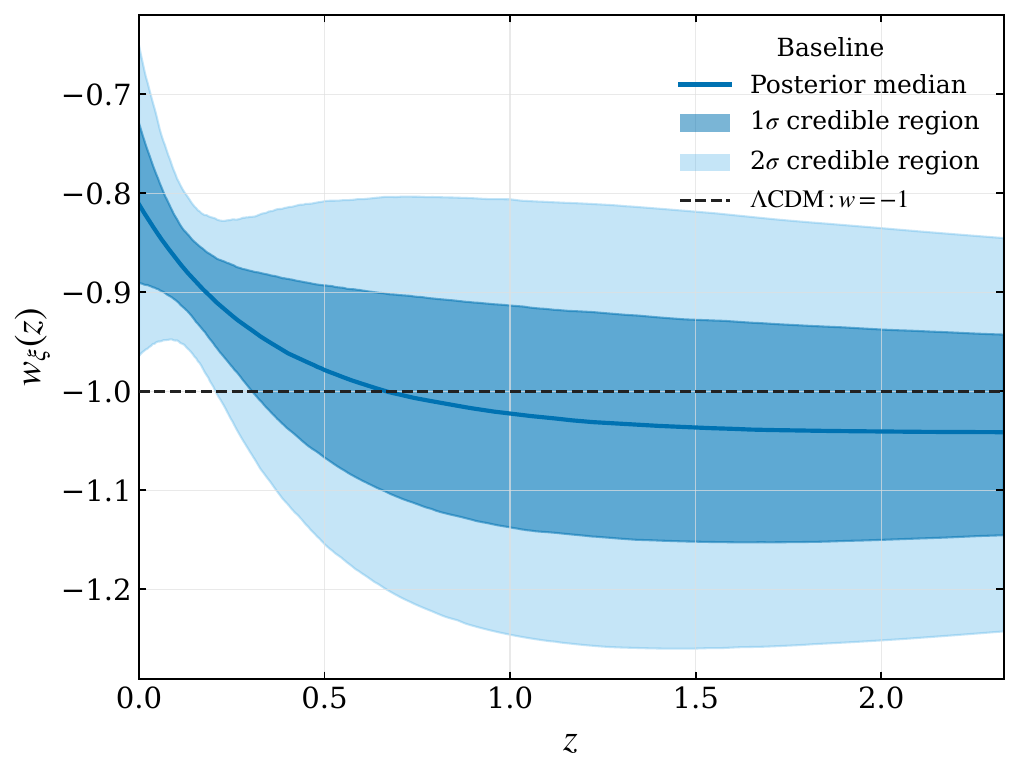}\hfill
	\includegraphics[width=.48\textwidth]{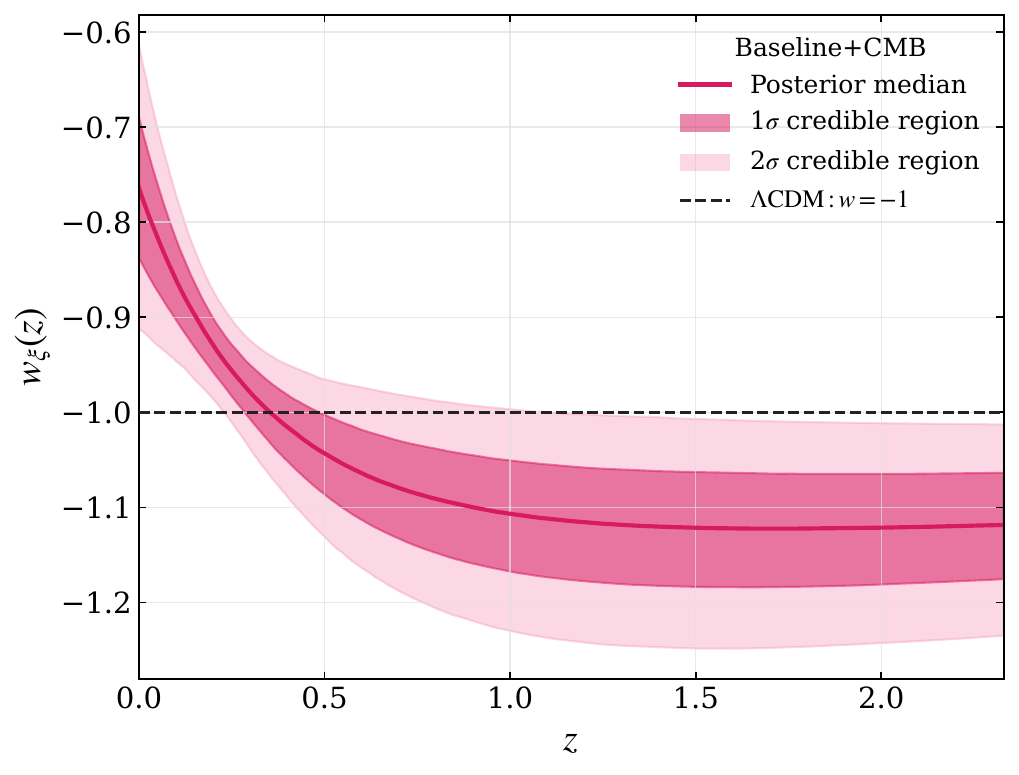}
	\caption{Posterior reconstruction of $w_\xi(z)$ in $\alpha\beta$CDM.  Left:
		Baseline with a free $r_d$.  Right: Baseline+CMB.  Solid curves show pointwise
		posterior medians; dark and light bands enclose the central 68.27\% and 95.45\%
		intervals.  The dashed line is the $\Lambda$CDM value $w=-1$.}
	\label{fig:w_reconstruction}
\end{figure*}

Figure \ref{fig:model_selection_dashboard} makes the contrast between local
fit improvement and global model support visually explicit.  The first panel
shows similar nominal Wilks significances for CPL and $\alpha\beta$CDM. The second shows that DIC favors both after
penalizing their posterior effective complexity.  The evidence panel instead
places both near zero because it averages the likelihood over the entire prior
volume.  The similar peak improvements describe two fits to the same observations with the same nested null. They cannot be combined as independent evidence for evolving dark energy.

\begin{table*}[!t]
\caption{Sensitivity to the half-width $L$ of the shape priors and to the minimum live point count. The first two evidence differences are relative to $\Lambda$CDM. The third measures the effect of freeing $\beta$. The Error column identifies the meaning of $\pm$ in the three evidence columns. Seed SD denotes the sample standard deviation of three paired differences about their arithmetic mean. It measures run-to-run scatter only. NS denotes the propagated integration error for a single comparison. The final column gives the crossing probability within $\alpha\beta$CDM from Eq.~\eqref{eq:cross_prob}, averaged over seeds where applicable.}
\label{tab:prior_robustness}
\centering
\begin{tabular*}{\textwidth}{@{\extracolsep{\fill}}lccccccc@{}}
\toprule
Data & $L$ & $N_{\rm live}$ & Error & $\Delta\ln Z_\alpha$ & $\Delta\ln Z_{\alpha\beta}$ &
$\ln Z_{\alpha\beta}-\ln Z_\alpha$ & $P_{\rm cross}$ (\%) \\
\midrule
Baseline & 1.5 & 800 & NS & $2.78\pm0.24$ & $2.25\pm0.26$ & $-0.53\pm0.23$ & 66.9 \\
 & 3 & 800 & Seed SD & $1.63\pm0.24$ & $0.98\pm0.26$ & $-0.65\pm0.11$ & 72.3 \\
 & 3 & 1600 & NS & $1.85\pm0.24$ & $0.99\pm0.15$ & $-0.86\pm0.23$ & 72.7 \\
 & 5 & 800 & NS & $1.29\pm0.26$ & $0.07\pm0.27$ & $-1.22\pm0.27$ & 72.5 \\
\midrule
Baseline+CMB & 1.5 & 800 & NS & $-0.31\pm0.29$ & $1.97\pm0.30$ & $2.28\pm0.35$ & 98.7 \\
 & 3 & 800 & Seed SD & $-0.99\pm0.26$ & $1.06\pm0.08$ & $2.05\pm0.30$ & 99.3 \\
 & 3 & 1600 & NS & $-0.90\pm0.23$ & $1.21\pm0.25$ & $2.11\pm0.27$ & 99.4 \\
 & 5 & 800 & NS & $-1.54\pm0.26$ & $0.32\pm0.24$ & $1.86\pm0.27$ & 99.4 \\
\bottomrule
\end{tabular*}
\end{table*}

\begin{figure*}[!t]
\centering
\includegraphics[width=.95\textwidth]{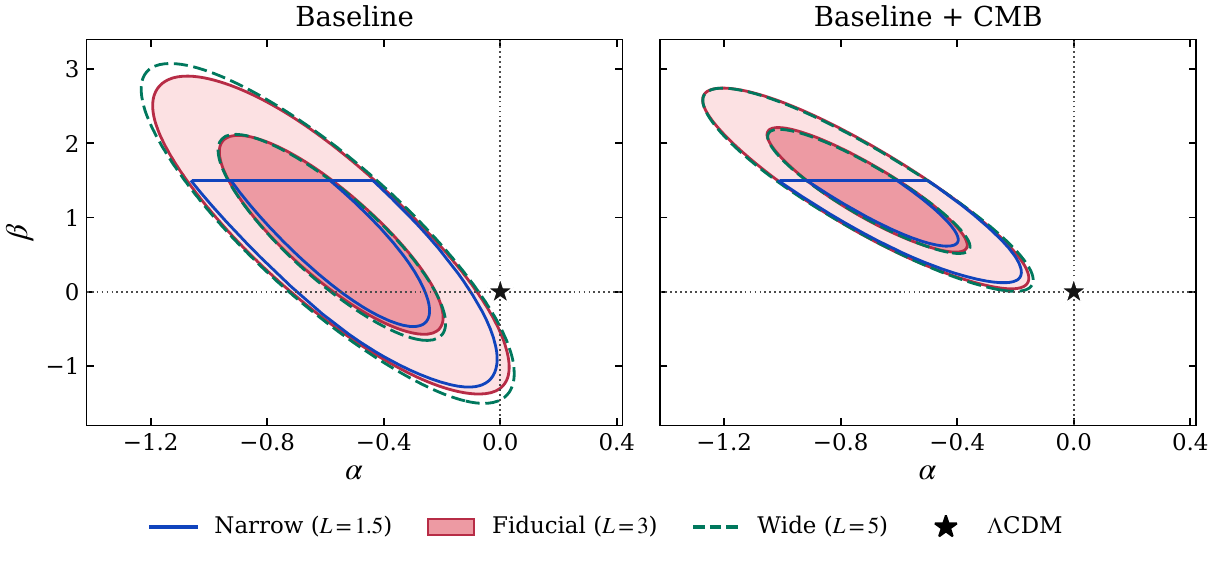}
\caption{Marginalized $\alpha\beta$CDM constraints for Baseline (left) and Baseline+CMB (right). Contours enclose approximately 68.27\% and 95.45\% of the posterior for each prior separately. We show the first 800-point realization at each width, using weighted \texttt{GetDist} density estimates with the prior bounds specified. The horizontal blue segments at $\beta=1.5$ trace the upper prior boundary. The star marks $\Lambda$CDM.}
\label{fig:prior_robustness}
\end{figure*}

\subsection{Reconstructed EoS}

Figure \ref{fig:w_reconstruction} propagates the complete equal-weight
$\alpha\beta$CDM posterior through Eq. \eqref{eq:bounded_w}.  The displayed
bands are pointwise credible regions, not simultaneous functional confidence
bands.  The present EoS has median $w_{\xi0}=-0.811$ for Baseline and $-0.764$ for Baseline+CMB. To quantify the crossing we use the original weighted samples of the joint posterior. For normalized sample weights $u_i$, Eq.~\eqref{eq:zcross} gives the estimator
\begin{equation}
 \widehat P_{\rm cross}=\sum_i u_i\,
 \mathbf{1}\!\left[\alpha_i(\alpha_i+2\beta_i)<0\right],
 \label{eq:cross_prob}
\end{equation}
where the indicator selects trajectories crossing $w_\xi=-1$ at finite $z>0$. We evaluate $z_{\rm cross}$ for each selected sample and renormalize its weight within this subset. This procedure retains the correlation between $\alpha$ and $\beta$. In particular, the median of their nonlinear ratio need not equal the crossing of the trajectory evaluated at the two marginal medians.

Within $\alpha\beta$CDM, $71.6\%$ of the Baseline posterior weight corresponds to a crossing, with a conditional median and central $68.27\%$ interval of $z_{\rm cross}=0.451^{+0.648}_{-0.179}$. The broad upper tail reflects trajectories near $\alpha+2\beta=0$, where the crossing can move to arbitrarily high redshift. With the Planck distance priors the crossing probability rises to $99.2\%$ and the conditional estimate tightens to $z_{\rm cross}=0.353^{+0.127}_{-0.068}$. In this combination, $97.3\%$ of the entire posterior weight places the crossing within $0<z<1$. The preferred branch is quintessence-like today and phantom above the crossing, approaching $w_\xi=-1$ at high redshift. These probabilities describe histories within $\alpha\beta$CDM. Model probabilities would additionally require prior odds and the evidences of the competing models. The crossing reconstruction, nominal Wilks significances and evidence differences are conditional on the Pantheon+ corrected magnitudes and covariance treatment and, for Baseline+CMB, on the Planck geometrical compression.

\subsection{\texorpdfstring{Robustness to prior choices and numerical convergence}{Robustness to prior choices and numerical convergence}}
\label{sec:robustness}

The shape priors in Table \ref{tab:parameter_priors} allow order-unity deviations in the present EoS through $w_{\xi0}+1=-\alpha/3$. Their widths are phenomenological. To separate sensitivity to these widths from numerical integration error, we carried out 32 additional nested sampling runs, 16 per data combination. We retained the original runs for the main constraints and all comparisons with CPL. For each free shape coefficient we used independent uniform priors on $[-L,L]$, with $L=1.5$, 3, or 5, keeping all other priors fixed.

At $L=3$ we ran each of the three models with three independent seeds at a minimum of 800 live points and once at 1600. At each alternative width we sampled the two extensions once with 800 live points. Their reference was the first 800-point $\Lambda$CDM realization for the same data. In direct comparisons between extensions the common reference cancels. We assigned a distinct random seed to each of the 32 robustness runs. For each fiducial 800-point replicate $r$ we computed $G_r=\ln Z_{\alpha\beta,r}-\ln Z_{\alpha,r}$. We then calculated the mean and sample standard deviation of these three differences, applying the same procedure to the contrasts with $\Lambda$CDM. These means summarize numerical reproducibility. These averages do not enter the primary Bayes factors. 

Figure \ref{fig:prior_robustness} shows why reducing and increasing $L$ have different effects. In the wide runs the fiducial box contains $99.36\%$ of the Baseline posterior mass and $99.89\%$ for Baseline+CMB. The narrow box retains only $81.19\%$ and $61.85\%$, respectively. With CMB information, the upper bound on $\beta$ cuts through the elongated posterior and shifts the median of $\beta$ from 1.35 in the wide run to 1.09. The anticorrelation between the coefficients moves the median of $\alpha$ from $-0.71$ to $-0.60$. Nevertheless, the crossing probability exceeds $98\%$ for all three widths in this combination.

Table \ref{tab:prior_robustness} shows that the evidence responds to the available prior volume even when the contours barely change. For a smaller half-width $l<L$ and $d$ free shape coefficients, the nesting of the uniform priors implies
\begin{equation}
 \ln Z_l-\ln Z_L=d\ln(L/l)+\ln P_L(\mathcal B_l\mid D),
 \label{eq:prior_identity}
\end{equation}
where $\mathcal B_l$ is the smaller box and $P_L$ is its posterior mass under the wider prior. Applying this identity to the $L=5$ chains reproduces the direct 800-point estimates for the first fiducial realization and the narrow runs to within 0.29 in $\ln Z$. The increase in evidence at small $L$ therefore depends on how much posterior mass is excluded along with the reduction in prior volume. Prior truncation reshapes the posterior at $L=1.5$. The comparison of $L=3$ and $L=5$ best isolates the volume effect.

For Baseline the evidence favors $\alpha$CDM over $\alpha\beta$CDM at every tested width. With CMB information, freeing $\beta$ instead increases $\ln Z$ by 1.86 to 2.28. This comparison within the thermodynamic hierarchy is more stable than the comparison with $\Lambda$CDM. For example, widening the priors from $L=1.5$ to 5 lowers $\Delta\ln Z_{\alpha\beta}$ from 1.97 to 0.32 for Baseline+CMB.

All 32 runs passed the insertion order diagnostic and had effective sample sizes above 3700. These checks probe the consistency of the sampling order and the precision of posterior summaries. Neither alone establishes the accuracy of the evidence integral. Only one achieved the target uncertainty of 0.10 in $\ln Z$. Individual estimated errors ranged from 0.085 to 0.392. For each extension the difference between the 1600-point $\Delta\ln Z$ and the mean of the three 800-point estimates was less than 0.8 times their combined numerical error, propagating the individual errors for the mean. Three realizations give only a limited estimate of the run-to-run scatter. For example, the dispersion of 0.08 for $\Delta\ln Z_{\alpha\beta}$ with Baseline+CMB accompanies individual integration errors of 0.425, 0.294 and 0.448. For each sampled parameter we compared the medians with the mean of the three 800-point medians. The largest displacement in the fiducial checks was 4.4\% or less of the corresponding mean central 68.27\% half-width. Increasing $L$ to 5 kept all displacements below 6\% on the same scale. All four primary thermodynamic evidence contrasts with $\Lambda$CDM agree with their 1600-point controls to within 1.32 combined numerical standard errors. The largest shift occurs for $\alpha\beta$CDM with Baseline+CMB, from $0.60\pm0.39$ to $1.21\pm0.25$. In the same runs the gain from freeing $\beta$ changes by only 0.10, from $2.01\pm0.35$ to $2.11\pm0.27$. The parameter estimates are stable, but small evidence differences warrant caution.

\section{Conclusions}
\label{sec:conclusions}

We have formulated and tested a bounded macroscopic thermodynamic representation of late-time dark energy.  Starting from $E_\xi=k_BT_\xi/\xi_q=\rho_\xi V$, the first law maps the evolution of $\xi_q$ exactly onto perfect-fluid conservation.  The construction is therefore a phenomenological reorganization of the homogeneous dark sector rather than an additional conservation equation.  Under the macroscopic closure $\bar\mu_q={\rm constant}$, Eq.~\eqref{eq:bounded_q} parametrizes a bounded deformation of the thermodynamic $q(z)$ trajectory relative to its $\Lambda$CDM form; the density history in Eq.~\eqref{eq:bounded_density} is then derived rather than independently assumed.  The cancellation of $q_0$ limits the inference to the shape of the background history. The data cannot distinguish a Tsallis origin from other microscopic descriptions with the same expansion history. This prescription provides a regular nested hierarchy, retains $\Lambda$CDM at $(\alpha,\beta)=(0,0)$, and approaches a cosmological constant EoS at high redshift.

The observational analysis combines CC, the full Pantheon+ corrected-magnitude likelihood, and correlated DESI DR2 BAO in the Baseline defined by Eq.~\eqref{eq:baseline_definition}.  Analytic marginalization of $M_B$ removes any imposed supernova absolute calibration.  Treating $r_d$ as a broad free parameter yields moderate evidence for $\alpha$CDM, $\Delta\ln Z=1.49\pm0.31$, together with a substantial peak improvement.  The $\beta$ direction of $\alpha\beta$CDM is not required by these data alone.  Adding the correlated Planck distance priors improves the relative peak fit of the two-parameter extension and gives $\alpha=-0.708\pm0.221$ and $\beta=1.354^{+0.534}_{-0.524}$.  The refined MAP improves by $\Delta\chi^2_{\rm MAP}=11.32$, corresponding to a nominal $2.92\sigma$ under the compressed likelihood, and $\Delta{\rm DIC}=-6.98$ favors $\alpha\beta$CDM after accounting for its posterior effective complexity.  The primary 800-point run yields $\Delta\ln Z_{\alpha\beta}=0.60\pm0.39$ relative to $\Lambda$CDM. At fixed fiducial priors, estimates range from 0.60 to 1.21 across the primary and control runs. This spread is compatible with numerical integration errors and none of the runs provides decisive support over $\Lambda$CDM.

The CPL benchmark reinforces this interpretation.  With the identical Baseline+CMB likelihood, CPL reaches a nominal $3.08\sigma$ and $\Delta{\rm DIC}=-8.77$, close to the $\alpha\beta$CDM performance, but has $\Delta\ln Z=0.04\pm0.43$.  The two parametrizations produce similar improvements in the peak likelihood with the same data. Their evidence differences depend on the adopted prior measures.

Within $\alpha\beta$CDM, the posterior weight of trajectories crossing the phantom divide increases from $71.6\%$ for Baseline to $99.2\%$ for Baseline+CMB. In the latter case the conditional crossing redshift is $0.353^{+0.127}_{-0.068}$. Repeated sampling and the increase in live points leave the parameter estimates stable. Changing the prior width has a larger effect on the evidence than varying the numerical settings. For Baseline+CMB the direct gain in $\ln Z$ from freeing $\beta$ ranges from 1.86 to 2.28 across the tested widths. The narrowest prior excludes about 38\% of the posterior mass inferred with the widest prior. The support for $\alpha\beta$CDM relative to $\Lambda$CDM weakens as the prior volume grows, even though the fiducial and wide priors give nearly identical parameter constraints. The inferred drag scale remains near $147\,$Mpc in both analyses, and the effective dark energy fraction at decoupling is negligible in the Planck-calibrated fits.  The extended models shift $H_0$ slightly downward rather than producing a high-$H_0$ branch and hence do not alleviate the Hubble tension.  The principal scientific result is therefore twofold: current background data constrain a nontrivial dynamical direction in this thermodynamic representation, but Bayesian evidence does not yet require it over the cosmological constant.  The distinction between a localized likelihood improvement and global model support is central to interpreting present indications of evolving dark energy.

Several extensions are needed for a definitive physical interpretation.  The Planck compression retains background geometry but not the full perturbation, polarization, lensing, and growth information.  Implementing the effective sector in a Boltzmann solver would enable a full-CMB likelihood and tests of perturbative stability.  Growth-rate and weak-lensing measurements would determine whether the preferred background trajectory remains viable beyond distances.  Independent tests with alternative supernova compilations and BAO subsets, as well as a microscopic closure for the coupled evolution of $q$, $\bar\mu_q$, and $T_\xi$ will be essential for establishing whether the macroscopic representation corresponds to fundamental dark sector physics or remains an economical effective description.

\begin{acknowledgments}
LLS, ARQ, KELF, and BWNR thank the Para\'iba State Research Foundation (FAPESQ-PB) for financial support.  ARQ also acknowledges the support of CNPq under process number 306884/2026-7. KELF gratefully acknowledges financial support from CNPq and FAPESQ-PB through the PROFIX and Paraíba sem Fronteiras mobility programs. KELF also acknowledges the support of the ENSEMBLE3 project, which is carried out within the 2.1 International Research Agendas programme of the Foundation for Polish Science co-financed by the European Union under the European Funds for Smart Economy 2021-2027 (FENG.02.01-IP.05-0044/24), project (MAB/2020/14), which is carried out within the International Research Agendas Programme (IRAP) of the Foundation for Polish Science co-financed by the European Union under the European Regional Development Fund and the Teaming Horizon 2020 programme (GA. No. 857543) of the European Commission and the project of the Minister of Science and Higher Education "Support for the activities of Centers of Excellence established in Poland under the Horizon 2020 program" under contract No. MEiN/2023/DIR/3797. BWNR also gratefully acknowledges the support from FAPESQ-PB for his research exchange in China through the Para\'iba sem Fronteiras program (grant No. 1944/2026), and expresses his sincere gratitude to the Purple Mountain Observatory, Chinese Academy of Sciences (PMO-CAS), for its hospitality.
\end{acknowledgments}

\section*{References}

\bibliography{mybibfile}

\end{document}